\documentclass[aps,physrev,reprint,superscriptaddress]{revtex4-2}

\usepackage{graphicx}% Include figure files
\usepackage{amsmath,amssymb}
\begin{document}

\title{Simulation Study of Reducing the Energy Spread of the Low-Energy Slow-Extracted Beam in the XiPAF-Upgrading Synchrotron by the Longitudinal Localized Excitation Slow Extraction Method}

\author{C. H. Li}
\author{H. J. Yao}
\affiliation{National Engineering Research Center of Dangerous Articles and Explosives Detection Technologies, Tsinghua University, Beijing 100084, China}
\affiliation{Department of Engineering Physics, Tsinghua University, Beijing 100084, China}

\author{W. B. Ye}
\affiliation{National Key Laboratory of Intense Pulsed Radiation Simulation and Effect, Northwest Institute of Nuclear Technology, Xi’an 710024, China}

\author{Y. Xiong}
\author{S. X. Zheng}
\email[Contact author:]{zhengsx@tsinghua.edu.cn}
\affiliation{National Engineering Research Center of Dangerous Articles and Explosives Detection Technologies, Tsinghua University, Beijing 100084, China}
\affiliation{Department of Engineering Physics, Tsinghua University, Beijing 100084, China}

\begin{abstract}
With the development of application scenarios such as ultrahigh dose rate (FLASH) radiotherapy and space radiation environment simulation, increasingly stringent requirements are being placed on slow-extracted beam parameters such as energy spread, intensity, and ripple. A longitudinal localized excitation slow extraction method is proposed, in which transverse excitation is applied only to the edge phase interval of the bunch longitudinal phase space. Since the particles in this region possess a low energy spread, the method can effectively reduce the extracted beam energy spread. In addition, due to the low line density in this region, the method is theoretically expected to suppress the strong space-charge effects in low-energy slow extraction.
Based on the parameters of the XiPAF-Upgrading Synchrotron, simulations including space charge effects were performed with the Xsuite to study the reduction of extracted beam energy spread in 10 MeV proton slow extraction by longitudinal localized excitation. Under the operating conditions considered in this work, the results show that the energy spread standard deviation of the localized excitation extracted beam was only about 21\% and 34\% of those of the circulating beam and the radio-frequency knock-out (RF-KO) extracted beam, respectively. The physical origins of two non-ideal phenomena, extraction outside the excitation interval and the non-ideal extraction arm, are analyzed, and suppression methods are proposed. The method is applicable to slow-extraction scenarios requiring a small energy spread, and is of great significance for improving the extracted beam quality and broadening the applications of slow extraction.
\end{abstract}

%\keywords{Third-order resonant slow extraction; Longitudinal localized excitation; RF-KO; Energy spread; Xsuite}

\maketitle

\section{\label{sec:intro}Introduction}

In a synchrotron, third-order resonant slow extraction is a key technique for delivering a continuous, stable extracted beam, and is widely used in applications such as proton therapy, space radiation environment simulation and material irradiation experiments\cite{Wang2022XiPAF,Zhang2023SAPT,Shi2019HIMM}. Common third-order resonant slow extraction methods include varying the quadrupole parameters, varying the beam energy, and applying radio frequency knock-out (RF-KO). The RF-KO method has been widely adopted by major medical accelerator facilities such as HIT, CNAO, and HIMAC, because it leaves the accelerator optics unchanged and allows precise control of the extracted beam intensity and time structure\cite{Noda2002RFKO,Niedermayer2026KO,Savazzi2019CNAO,Sato2007HIMAC}. It applies a continuous periodic excitation that gradually increases the beam emittance and, by modulating the excitation signal amplitude, controls the time structure of the extracted beam precisely, thereby realizing a uniform extraction.

With the continuous development of accelerator applications, high-precision scenarios such as proton ultrahigh dose rate (FLASH) radiotherapy and high-intensity extraction impose increasingly stringent requirements on the quality parameters of the extracted beam\cite{Kim2022FLASH,Pari2021FreqResponse,CortesGarcia2022HIT,Pivi2024Gantry}. In the RF-KO slow extraction method, the transverse excitation acts on the entire bunch, so the extracted beam energy spread coincides with the overall energy spread of the circulating bunch. The energy spread can usually be reduced by slowly lowering the RF voltage to lengthen the bunch. This process must be performed adiabatically to keep the longitudinal emittance $\varepsilon_s$ as unchanged as possible. The energy spread is proportional to $\varepsilon_s$ and inversely proportional to the bunch phase width; when the cavity voltage is reduced to zero and the bunch phase is stretched to $2\pi$, the energy spread reaches its theoretical lower limit of $\varepsilon_s/(2\pi)$. However, controlling the energy spread by adjusting the RF cavity voltage has evident limitations. First, in scenarios such as continuous line-scan, where acceleration or deceleration and extraction proceed simultaneously, the cavity voltage cannot be adjusted to reduce the energy spread. Second, for fast energy-switching extraction, the time available for adjusting the cavity voltage is too short; the adiabaticity of the process deteriorates significantly, and the beam energy spread increases instead. Third, in low-energy slow extraction, the beam itself possesses a relatively large energy spread. Because the conventional RF-KO method acts indiscriminately on the entire bunch, the extracted beam's energy spread approximately equals the overall energy spread of the circulating beam, making it difficult to satisfy the requirements of applications demanding a small extracted beam energy spread.. In addition, in RF-KO slow extraction, the strong space-charge effect at low energy makes the beam respond to the excitation mainly through centroid oscillation, while the emittance growth process is suppressed, making a uniform extraction difficult to achieve\cite{Cousineau2003SpaceCharge,Franchetti2017Coupling}. Such space-charge-induced coherent motion severely constrains the beam quality and extraction efficiency of low-energy slow extraction.
.
To address the problems of large energy spread and strong space charge effects in low-energy RF-KO slow extraction, the longitudinal localized excitation slow extraction method is proposed\cite{Xiong2025Localized,Li2025EnergySpread,Li2026Bayesian}. In this method, the transverse excitation signal is confined to the edge region of the bunch longitudinal phase space, so that only particles in this region receive a transverse excitation. Because particles in the edge region of the longitudinal phase space naturally have a small energy spread and a low longitudinal line density, the method achieves a selective extraction of low energy spread particles while suppressing the adverse influence of space charge effects on the extraction. The method does not depend on the overall bunch energy spread; even when the overall bunch energy spread is large, it can still effectively extract the low-energy-spread particles at the longitudinal phase space edge. This paper targets the low-energy slow extraction scenario of the XiPAF-Upgrading Synchrotron and uses the Xsuite developed by CERN to perform tracking simulations, systematically studying the capability of the longitudinal localized excitation method to reduce the energy spread of the low-energy slow-extracted beam.

The paper is organized as follows: Section~\ref{sec:principle} introduces the basic principles of third-order resonant slow extraction and of the longitudinal localized excitation method; Section~\ref{sec:sim} presents the simulation parameter settings and quantitatively evaluates the reduction of the extracted beam energy spread through comparison with RF-KO method under identical conditions; Section~\ref{sec:disc} discusses the non-ideal phenomena and prospects of the longitudinal localized excitation; and Section~\ref{sec:conclusion} provides the conclusions.

\section{\label{sec:principle}Principle of the Longitudinal Localized Excitation Slow Extraction}

\subsection{\label{sec:rfko}Basic Principle of RF-KO Third-Order Resonant Slow Extraction}

\begin{figure}[htbp]
\centering
\includegraphics[width=0.95\columnwidth]{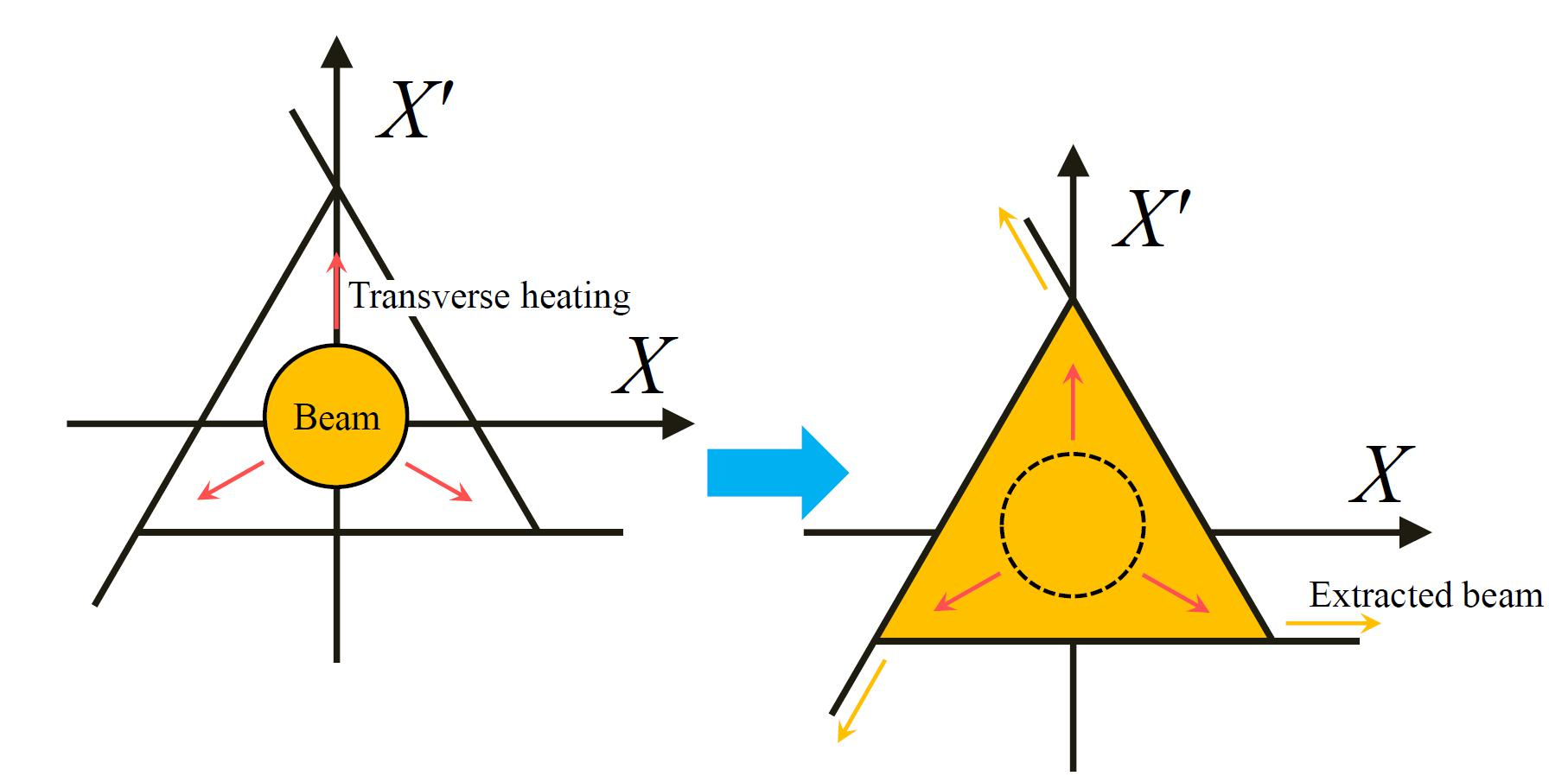}%
\caption{Schematic of RF-KO third-order resonant slow extraction. The transverse RF excitation steadily grows the beam emittance.}
\label{fig:rfko}
\end{figure}

Third order resonant slow extraction sets the horizontal tune near the third-order resonance line and applies a sextupole field at a suitable location, thereby driving the beam into third-order resonance and forming a stable triangular area in the transverse phase space. Under the resonant drive, the particle emittance grows continuously until it exceeds the stable triangle area; the particle then moves along the boundary of the stable triangle and leaves it\cite{Nagaslaev2019Multipoles,Bryant2018Resonant,CortesGarcia2024BeamResponse}. With an electrostatic septum (ES) and a septum magnet placed at suitable locations on the ring, the particles outside the stable area can be extracted. As the stable area is reduced or the particle transverse amplitude increased, the particles inside the stable area continuously enter the unstable area; this process is called the extraction drive. The RF-KO method applies a transverse RF electric field to drive the beam emittance growth, so that the beam leaves the stable area and is extracted along the separatrix, as shown in Fig.~\ref{fig:rfko}.

Under the transverse RF field, the transverse equation of motion of a particle in the synchrotron becomes\cite{Lee2019Accelerator}
\begin{equation}
x''+K_x(s)x=\theta\sin(2\pi f_k t)\sum_{n=-\infty}^{+\infty}\delta(s-nC)
\end{equation}
where $K_x(s)$ is the horizontal focusing function, $C$ is the ring circumference, $f_k$ is the excitation frequency, $\theta$ is the excitation amplitude. Since the RF-KO acts on a particle only when it passes through the RF-KO location, the $\delta$ function is used to describe this localized action. With the Floquet transformation $X=x/\sqrt{\beta}$, $\Phi=\frac{1}{Q_x}\int_{0}^{s}ds/\beta$, and using $\Phi$ as the variable, the transverse equation of motion becomes
\begin{equation}
\frac{d^2X}{d\Phi^2}+Q_x^2X=\frac{Q_x\sqrt{\beta_0}\theta}{2\pi}\sum_{n=-\infty}^{+\infty}\sin\!\left[\left(n+\frac{f_k}{f_{\mathrm{rev}}}\right)\Phi\right]
\end{equation}
where $f_{\mathrm{rev}}$ is the revolution frequency of the reference particle and $\beta_0$ is the beta function at the RF-KO location. From the resonance condition of forced oscillation, resonance occurs when
\begin{equation}
Q_x=\pm\left(N+\frac{f_k}{f_{\mathrm{rev}}}\right)
\end{equation}

Hence the transverse RF electric field excitation frequency must satisfy $f_k=(N\pm q_f)f_{\mathrm{rev}}$, where $N$ is an integer and $q_f$ is the fractional part of the tune. When the excitation frequency satisfies the resonance condition, the beam emittance grows continuously under the RF-KO excitation. HIMAC researchers derived the amplitude modulation function of the RF-KO excitation from the phase space distribution evolution during the RF-KO extraction\cite{Noda1996RFfield,Furukawa2004Spill}, enabling precise control of the time structure of extracted beam.

In the RF-KO method, the transverse excitation acts indiscriminately on the entire bunch, so the energy spread of extracted beam essentially coincides with that of the overall circulating beam. The usual way to lower it is to adiabatically reduce the RF cavity voltage before extraction so as to broaden the longitudinal bunch distribution; the theoretical limit is the longitudinal emittance $\varepsilon_s$ divided by $2\pi$, reached only when the cavity voltage is reduced to zero. As discussed in the Introduction, this voltage-lowering approach has inherent drawbacks. To obtain an extracted beam with an even smaller energy spread, we propose the longitudinal localized excitation method.

\subsection{\label{sec:llse}Principle and Advantages of the Longitudinal Localized Excitation Method}

\subsubsection{Principle}

In a synchrotron, the longitudinal motion of a particle can be described by the Hamiltonian\cite{Lee2019Accelerator}

\begin{equation}
\begin{gathered}
H(\phi,\delta_p) = \tfrac{1}{2}h\omega_s\eta_s\delta_p^2 \\
\quad +\frac{\omega_s eV_0}{2\pi \beta_s^2E_0}\!\left[\cos\phi-\cos\phi_s+(\phi-\phi_s)\sin\phi_s\right]
\end{gathered}
\end{equation}
where the subscript $s$ denotes the synchronous particle, $\omega_s=\beta_s c/R_s$ is the angular revolution frequency, $\eta_s$ is the slip factor, $\delta_p$ is the momentum spread, $V_0$ is the RF cavity voltage, $\beta_s$ is the relative velocity, $E_0$ is the total energy of the particle, $h$ is the harmonic number, and $\phi_s$ is the synchronous phase.

\begin{figure}[htbp]
\centering
\includegraphics[width=0.95\columnwidth]{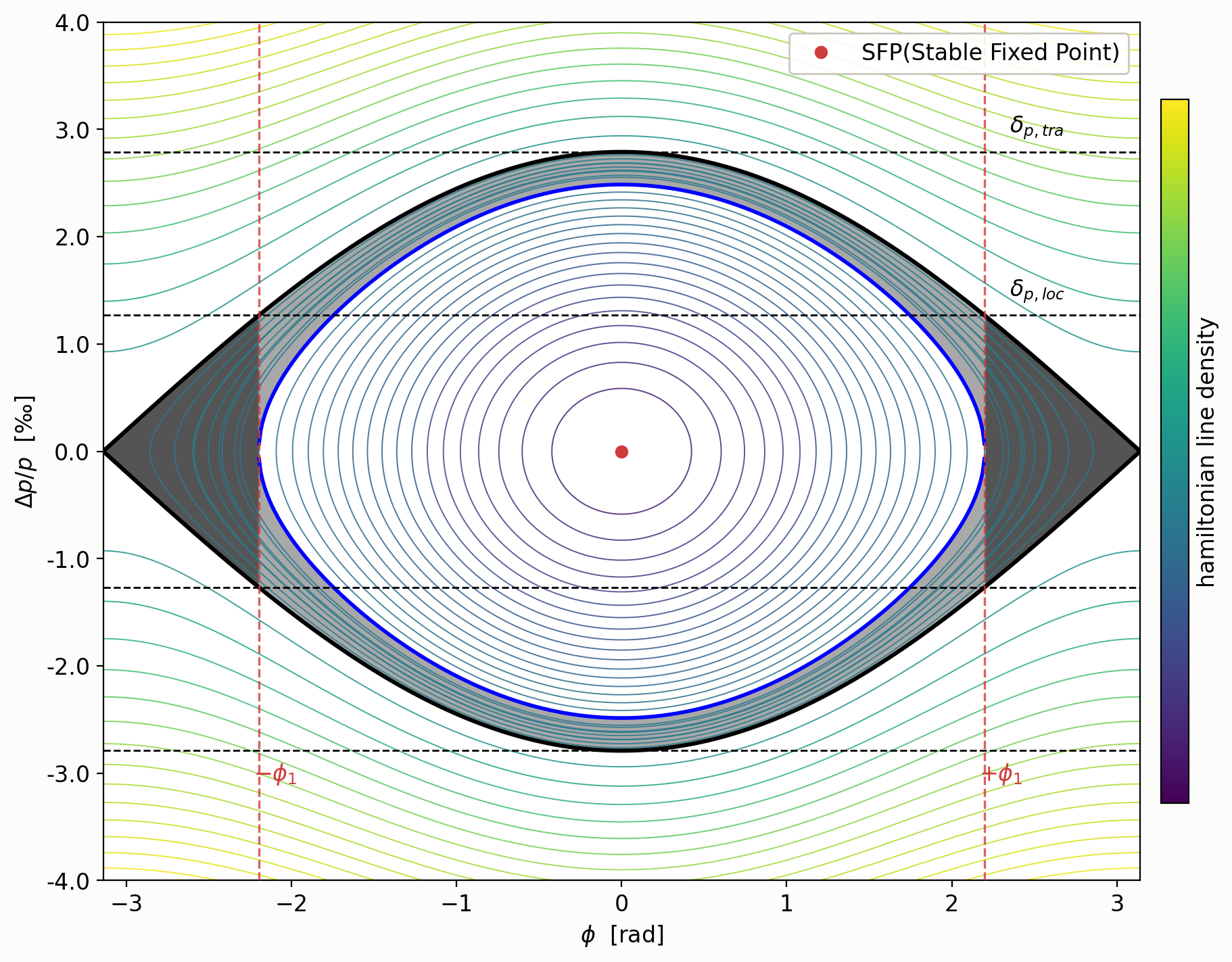}%
\caption{Schematic of the longitudinal localized excitation principle. The black solid curve is the bucket boundary, and the blue curve is the constant-Hamiltonian contour passing through the point $(\phi_1,0)$. The dark-gray regions $[-\pi,-\phi_1]\cup[\phi_1,\pi]$ are the excitation intervals; the light-gray regions represent the regions where particles can enter the excitation intervals through longitudinal motion.}
\label{fig:hamiltonian}
\end{figure}

Figure~\ref{fig:hamiltonian} shows the longitudinal Hamiltonian contours under a specific set of parameters, together with the excitation intervals of the longitudinal localized excitation method. The horizontal axis $\phi$ is the RF phase of the particle relative to the synchronous particle, and the vertical axis $\delta_p$ is the momentum spread of the particle relative to the synchronous particle.  The momentum spread is also related to the energy spread through: 
\begin{equation}
\label{eq:p2e}
\begin{gathered}
\delta_p=\Delta p/p=\frac{1}{\beta_s^2}\frac{(\gamma_s-1)}{\gamma_s}\frac{\Delta E}{E_k}
\end{gathered}
\end{equation}
where $\gamma_s$ is the Lorentz factor, $\Delta E$ is the energy deviation between off-momentum particle and synchronous particle and $E_k$ is the kinetic energy of the synchronous particle. The energy spread $\delta_E=\Delta E/E_k$ is proportional to the momentum spread. In the longitudinal phase space $(\phi,\delta_p)$, particles move along constant-Hamiltonian curves. As seen from the figure, on the same Hamiltonian contour, the closer the particle phase is to $0^\circ$, the larger the energy spread. In the edge region of longitudinal phase space, the particle density is low and the particles there have a relatively small energy spread. This feature provides the physical basis for the longitudinal localized excitation method.

The core principle of the longitudinal localized excitation method is to confine the transverse excitation signal to the edge phase interval of the bunch longitudinal phase space and to apply a transverse excitation only to the particles in that interval, thereby extracting low energy spread particles. As illustrated in Fig.~\ref{fig:hamiltonian}, the excitation signal exists only in the intervals $[-\pi,-\phi_1]\cup[\phi_1,\pi]$ of the longitudinal phase space (the dark-gray regions). Low energy spread particles in these intervals are excited, gain emittance, and are then extracted. Because the particles also move in the longitudinal phase space, those in the light-gray region gradually travel along the constant-Hamiltonian curves into the excitation intervals and are extracted; the maximum momentum spread of the extracted particles is therefore $\delta_{p,\mathrm{loc}}$. As the boundary phase increases beyond $\phi_1$ toward $\pi$, the maximum momentum spread of the particles in the corresponding excitation interval is smaller, so the momentum spread of the extracted particles is also smaller. In the RF-KO method, the excitation signal excites the entire bunch, and the extracted beam energy spread equals the overall energy spread of the circulating bunch, with a maximum of $\delta_{p,\mathrm{tra}}$. The longitudinal localized excitation method can therefore effectively reduce the energy spread of the extracted particles. As seen from the figure, particles in the white region cannot move into the excitation intervals and thus will not be extracted. Hence, to extract the entire bunch, the excitation signal must be expanded gradually from the edge region toward the central region until it covers the whole bunch.

It is worth noting that the excitation interval can be either the double-sided interval $[-\pi,-\phi_1]\cup[\phi_1,\pi]$ or a single-sided interval ($[-\pi,-\phi_1]$ or $[\phi_1,\pi]$). Since particles move along the longitudinal constant-Hamiltonian curves, they will move into the excitation interval whether it is double-sided or single-sided.

To achieve the extraction of the entire bunch, this paper uses a duty-cycle-tunable square wave signal to excite the particles in the edge region of the longitudinal phase space. Since a square wave can be expanded in a Fourier series as a superposition of harmonics, the resonance condition of the localized square-wave excitation, analogous to that of the RF-KO excitation, is

\begin{equation}
Q_x=\pm\left(N\pm\frac{nf_k}{f_{\mathrm{rev}}}\right),\quad n=1,2,\ldots
\end{equation}

where $N$ is an integer, $f_k$ is the repetition frequency of the square wave, and $n=1,2,\ldots$ labels the harmonic orders.

From the above equation, it can be seen that for the third-order resonance, if the fundamental frequency (i.e., the repetition frequency $f_k$) equals the revolution frequency of the reference particle, then $nf_k/f_{\mathrm{rev}}$ is an integer, and no harmonic can excite the resonance of particles whose tunes are close to the third-order resonance line. This paper therefore chooses the repetition frequency of the square wave to be $1/3$ of the reference particle revolution frequency, so that $nf_k/f_{\mathrm{rev}}=n/3$; except for the harmonics whose orders are multiples of 3, all other harmonic components contribute to driving the particle resonance. In normalized transverse phase space, a particle whose tune is close to the third-order resonance line returns to a position near its initial one every three revolutions. Exciting once every three turns therefore also keeps the kick direction experienced by the particles as consistent as possible, so that their emittance grows continuously.

\begin{figure}[htbp]
\centering
\includegraphics[width=0.95\columnwidth]{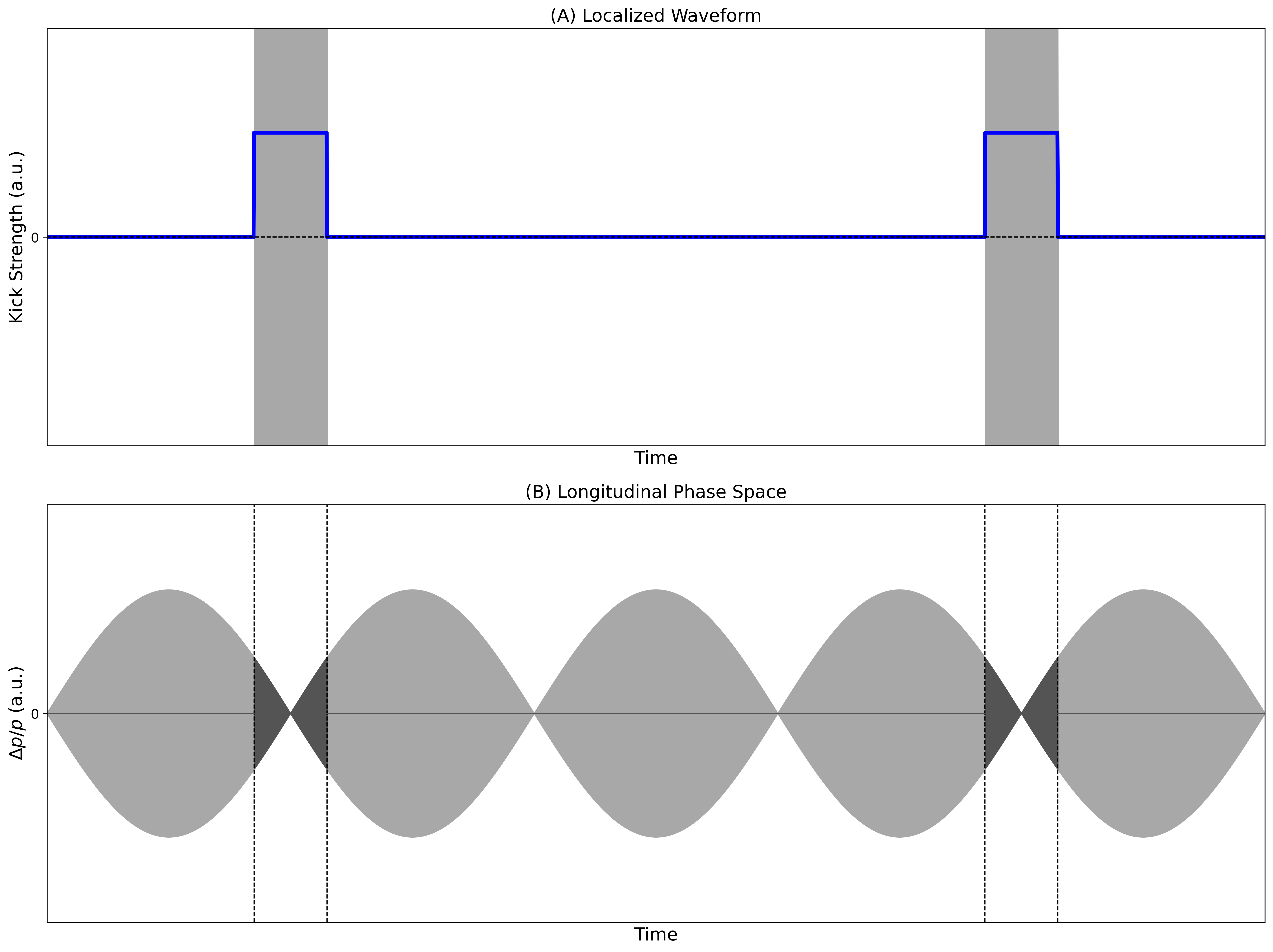}
\caption{Localized square wave excitation signal.}
\label{fig:sw}
\end{figure}

The square wave signal is sketched in Fig.~\ref{fig:sw}. The signal excites the bunch once every three turns, each time acting only on the low energy spread particles within the excitation interval. During the extraction, the duty cycle of the square wave is gradually increased, so that the excitation interval keeps expanding. When the duty cycle reaches $1/3$, the excitation covers the particles over a whole revolution period, thereby extracting the entire bunch. For single-sided excitation, the excitation interval needs to expand in only one direction.

\subsubsection{Advantages}

Based on the above physical principles, the longitudinal localized excitation method has the following notable advantages:

\paragraph*{(1) Reducing the extracted beam energy spread.} The longitudinal localized excitation method applies kicks only to the low-energy spread edge region, realizing a selective extraction of low energy spread particles. Theoretically, the upper limit of the extracted beam energy spread is determined by the initial boundary position and the expansion rate of the excitation interval. This advantage is independent of the overall bunch energy spread; even when the overall bunch energy spread is large, the localized excitation method can still effectively extract low energy spread particles.

\paragraph*{(2) Suppressing space charge effects.} Because the space-charge force scales with the beam line density, and the longitudinal edge region has a much lower particle density than the central region, the space-charge effect is inherently weaker there. The longitudinal localized excitation method acts on this low density region, which helps suppress adverse phenomena such as space-charge-induced bunch centroid oscillation, ensuring the stability of the extraction process and the quality of the extracted beam.

\paragraph*{(3) Reducing the extracted beam ripple.} As indicated by the relation between the extracted beam intensity and the particle density at the edge of the stable region~\cite{Ye2022TuneRipple,Ye2024Spill}, a lower particle density near the stable-region boundary results in a smaller ripple amplitude of the extracted beam at the discrete frequencies of the magnet power-supply ripple. In the longitudinal localized excitation method, an effective reduction of the energy spread requires an excitation amplitude much larger than that of the conventional RF-KO method. This larger excitation amplitude drives faster emittance growth, so that particles enter the unstable region more rapidly during slow extraction, which manifests macroscopically as a lower particle density near the stable-region boundary. Consequently, the localized transverse excitation can significantly suppress the beam spill ripple.

Compared with the conventional RF-KO excitation method, the longitudinal localized excitation method is suited to three typical application scenarios. First, research fields demanding stringent beam quality, where the method can effectively reduce the extracted beam energy spread and meet some high-precision experimental needs. Second, extraction with a large RF cavity voltage or poor adiabaticity, where the method can effectively reduce the extracted beam energy spread without lowering the cavity voltage; it is applicable to large energy spread scenarios in which particle acceleration or deceleration and extraction proceed simultaneously, and to scenarios where the cavity voltage adjustment time is too short to maintain adiabaticity. Third, extraction under high intensity conditions, where the method can effectively weaken the strong space-charge effect in high intensity slow extraction.

Among the above three advantages, this paper carries out a systematic simulation study only of the reduction of the extracted beam energy spread; dedicated quantitative evaluations of the space-charge suppression and ripple reduction are beyond the scope of this paper and are left for future work.

\section{\label{sec:sim}Simulation Method and Results}

\subsection{\label{sec:setup}Facility and Simulation Tools}

The XiPAF-Upgrading Project upgrades the original Xi'an 200~MeV Proton Application Facility (XiPAF) by modifying the injector, the synchrotron, and the beam-transport lines, and adding a heavy-ion experimental beam line. It will provide proton and heavy-ion beams including $^4$He$^+$, $^{12}$C$^{4+}$, $^{28}$Si$^{8+}$, $^{40}$Ar$^{11+}$, $^{84}$Kr$^{18+}$, and $^{209}$Bi$^{32+}$, to meet the scientific-research need of simulating a real space ion-radiation environment\cite{Wang2022XiPAF,Wang2024XiAn}. At present, the XiPAF-Upgrading accelerator has been installed and beam-commissioned. This paper carries out a simulation study of the longitudinal localized excitation slow extraction method for reducing the extracted beam energy spread, based on the parameters of the XiPAF-Upgrading Synchrotron. The simulations aim to provide a theoretical basis for subsequent low-energy proton longitudinal localized excitation slow extraction experiments on this facility, and to guide the parameter selection and the energy spread control strategy during actual beam commissioning.

The circumference of the XiPAF-Upgrading Synchrotron is 39.96~m, and its extraction system adopts the RF-KO third-order resonant slow extraction scheme, with a proton extraction energy range of 10--200~MeV. For the 10~MeV proton slow extraction, the synchrotron adopts an RF-KO slow extraction scheme with the tune below the third-order resonance line. With the extraction tune set below the resonance line, the negative tune shift induced by the space charge effect moves the horizontal tune of the particles farther away from the resonance line, which effectively avoids the beam loss caused by the strong space charge effect during the sextupole field ramp. The extraction parameters corresponding to the below-resonance-line RF-KO slow extraction scheme of the XiPAF-Upgrading Synchrotron are listed in Table~\ref{tab:extract}. Based on the advantage of the below-resonance-line slow extraction, this paper likewise sets the extraction tune below the third-order resonance line to study the longitudinal localized excitation slow-extraction scheme.

\begin{table}
\caption{\label{tab:extract}10~MeV proton RF-KO slow extraction parameters of the XiPAF-Upgrading Synchrotron.}
\begin{ruledtabular}
\begin{tabular}{lc}
Parameter & Value \\
\hline
Extraction energy & 10~MeV \\
Tune ($\nu_x/\nu_y$) & 1.6613 / 2.11 \\
Resonant sextupole SR1/SR2 (m$^{-3}$) & 5.4 / $-1.26$ \\
Chromaticity sextupole SC1/SC2 (m$^{-3}$) & $-6.3$ / 6.3 \\
ES anode-wire position (mm) & 35 (in / out) \\
ES deflection angle (mrad) & 12 \\
RF voltage during extraction (V) & 40 \\
Stable-area size ($\pi$~mm$\cdot$mrad) & 64 \\
\end{tabular}
\end{ruledtabular}
\end{table}

This paper uses the open-source program Xsuite developed by CERN for the particle tracking simulations. Xsuite is a modern Python-based accelerator physics simulation platform that integrates the strengths of traditional tools such as MAD-X, SixTrack, and PyHEADTAIL. It has been widely used in physics studies of large accelerator facilities such as the LHC, PS, and SPS, and its simulation results have been fully validated\cite{Iadarola2023Xsuite,Lopaciuk2025Xsuite}. In this work, Xsuite was extended with a localized excitation module that applies the excitation according to the current longitudinal phase of each particle.

\subsection{\label{sec:simres}Longitudinal Localized Excitation Slow Extraction Simulation}

\subsubsection{\label{sec:windowfb}Dynamically Moving Excitation-Interval Strategy and Feedback Control}

As described in Section~\ref{sec:llse}, to fully extract all the particles in the ring, the excitation interval must be gradually expanded from the bunch edge toward the center during the extraction; this strategy is called the dynamically moving excitation interval strategy. In the simulations of this paper, the excitation interval is chosen as the right single-sided one: the excitation interval at turn $n$ is $[\phi_{\text{th}}(n),\pi]$; during each tracked turn, the longitudinal phase $\phi$ of every surviving particle is computed, and a transverse excitation is applied only to the particles satisfying $\phi\ge\phi_{\text{th}}(n)$.

With a uniformly expanding excitation interval, the uniformity of the extracted beam intensity is significantly constrained by the bunch longitudinal density distribution. Since the bunch longitudinal density usually has a central-high, edge-low profile, an interval boundary scanning at a constant rate often yields a non-uniform extracted intensity with a ``central-high, head-and-tail-low'' feature. To alleviate this problem, this paper employs a real-time feedback control based on the extracted intensity on top of the uniform-scan strategy. Let the extraction start turn be $N_{\text{start}}$, the extraction end turn be $N_{\text{end}}$, the initial phase threshold be $\phi_{\text{th}}^{\text{start}}$. The moving rate of the excitation interval boundary is taken as the control variable: in each feedback period $\Delta T$, the currently extracted particle number $PV_n$ is measured and compared with the set value $SV$, giving the error signal $e_n=SV-PV_n$. The set value $SV$ is the average expected extracted number per feedback period, i.e., $SV=N_{\text{alive}}\Delta T/(N_{\text{end}}-N_{\text{start}})$, where $N_{\text{alive}}$ is the total number of particles in the ring when the excitation is turned on. The error $e_n$ is processed by an incremental PI controller, which outputs the rate correction for the next period and realizes the dynamic adjustment of the scan rate:

\begin{equation}
{\small
v_{n+1}=\mathrm{clip}\!\left(v_n+G\!\left[K_p(e_n-e_{n-1})+K_i e_n\right],\ v_{\min},\ v_{\max}\right)
}
\end{equation}

where $G$ is the controller gain, $K_p$ and $K_i$ are the proportional and integral gains, the upper and lower rate limits are taken as 0.5--1.5 times the linear reference rate $v_{\text{linear}}=\phi_{\text{th}}^{\text{start}}/(N_{\text{end}}-N_{\text{start}})$. The threshold $\phi_{\text{th}}(n)$ advances continuously turn by turn within each feedback period to avoid threshold steps at the period boundaries. In the final extraction stage, a uniform closing rate is used instead, so that the excitation interval finally covers the whole bunch, ensuring that the bunch is fully extracted.

This paper does not adopt amplitude feedback; instead, the excitation amplitude is kept at a high constant value ($150~\mu$rad) throughout. The reason is that the energy-spread-reduction mechanism of the longitudinal localized excitation imposes a requirement on the excitation amplitude: after a particle enters the excitation interval, it needs several excitations for its transverse amplitude to grow beyond the stable triangle before it is extracted. Only when this extraction response time is comparable to the time during which the particle moves within the excitation interval will the particle be extracted inside the excitation interval and the energy spread reduction effect be achieved. If the excitation amplitude is insufficient, the probability of a particle being extracted outside the excitation interval increases significantly, and the energy spread reduction effect degrades.

\subsubsection{Simulation Parameters and Results}

\paragraph*{(1) Simulation parameter settings.}
The synchrotron used in the simulation is built from the lattice of the XiPAF-Upgrading Synchrotron. The lattice is a six-fold symmetric layout containing 6 dipoles, 12 quadrupoles, and 4 sextupoles. The space-charge effect is simulated with a particle-in-cell (PIC) solver. The main parameters of the longitudinal localized excitation slow-extraction simulation are summarized in Table~\ref{tab:simparam}.

\begin{table*}
\caption{\label{tab:simparam}Main parameters of the longitudinal localized excitation slow extraction simulation.}
\begin{ruledtabular}
\begin{tabular}{llc}
Category & Parameter & Value \\
\hline
Beam & Particle species & proton \\
 & Extraction energy & 10~MeV \\
 & Macroparticle number & 30000 \\
 & Real particle number & $1\times 10^{10}$ \\
Extraction optics & Horizontal tune $\nu_x$ & 1.6613 \\
 & Vertical tune $\nu_y$ & 2.11 \\
 & Resonant sextupole SR1/SR2 strength (m$^{-3}$) & $5.4 / -1.26$ \\
 & Chromaticity sextupole SC1/SC2 strength (m$^{-3}$) & $-6.3 / 6.3$ \\
RF system & Cavity voltage during extraction $V_{\text{RF}}$ & 150~V \\
 & Harmonic number $h$ & 1 \\
 & Synchronous phase $\phi_s$ & $0^\circ$ \\
Excitation & Excitation-interval mode & right single-sided $[\phi_{\text{th}}(n),\pi]$ \\
 & Kick angle ($\mu$rad) & 150 \\
 & Excitation start turn $N_{\text{start}}$ & 5000 \\
 & Excitation end turn $N_{\text{end}}$ & 1000000 \\
 & Initial phase threshold $\phi_{\text{th}}^{\text{start}}$ & $0.71\pi$ \\
 & Excitation period $P$ & every 3 turns \\
\end{tabular}
\end{ruledtabular}
\end{table*}

\begin{figure}[htbp]
\centering
\includegraphics[width=0.95\columnwidth]{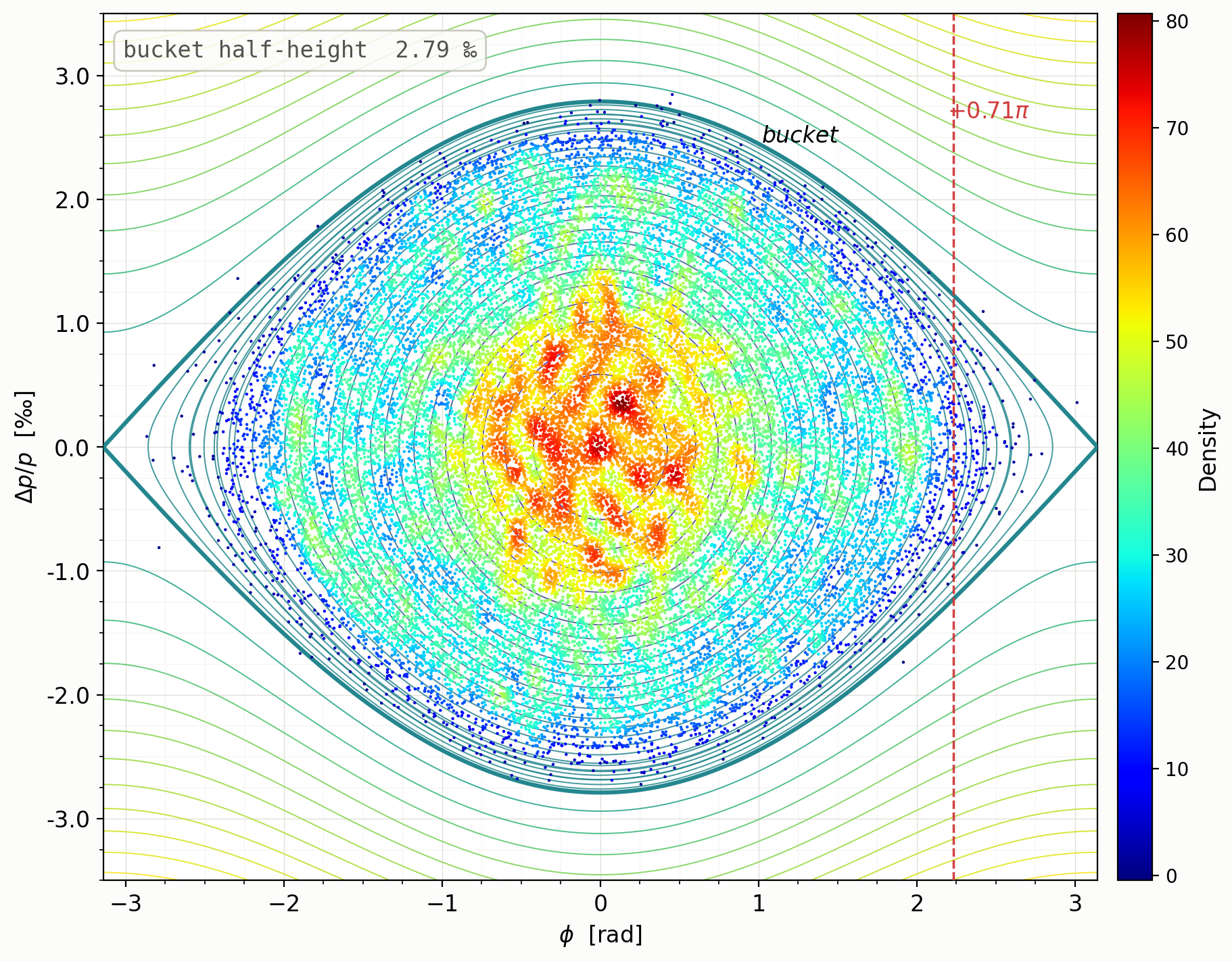}%
\caption{Initial longitudinal distribution of the beam in the longitudinal localized excitation simulation.}
\label{fig:initlocal}
\end{figure}

The initial distribution used in the simulation was obtained by lowering the cavity voltage of the captured and accelerated 10~MeV proton beam, as shown in Fig.~\ref{fig:initlocal}. Since the energy spread reduction of the longitudinal localized excitation method does not rely on lowering the cavity voltage to compress the beam energy spread, the cavity voltage was lowered only to 150~V, ensuring that more than 99.9\% of the particles were inside the bucket. The bucket half-height in $\delta_p$ is $2.8\times10^{-3}$, and the initial momentum spread standard deviation of the particles was $1.156\times10^{-3}$; according to Eq.~(\ref{eq:p2e}), the corresponding initial energy spread standard deviation was $2.30\times10^{-3}$. The initial right single-sided excitation interval was $[0.71\pi,\pi]$; the initial fraction of particles in this excitation interval was only 0.5\%.

\begin{figure}[htbp]
\centering
\includegraphics[width=\columnwidth]{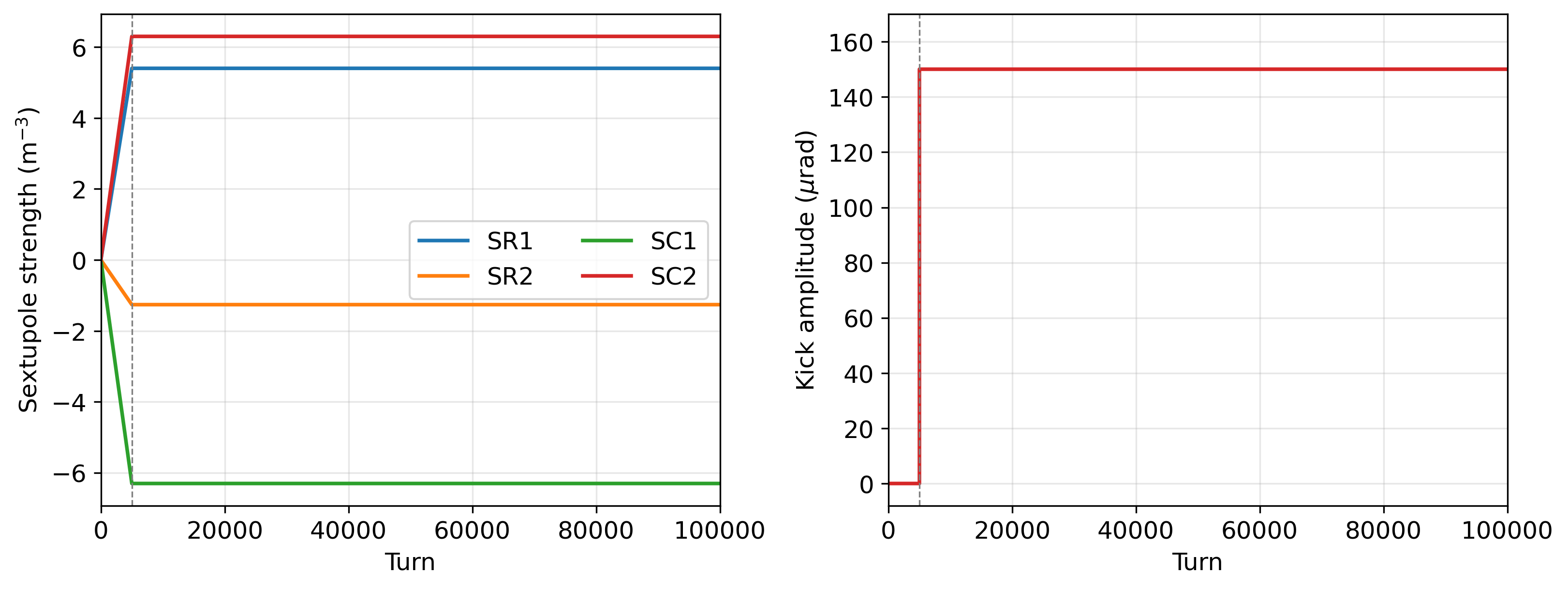}%
\caption{Timing of the sextupole strengths and the excitation amplitude (only 0--100000 turns are shown). Left: the sextupole field strengths ramp linearly from zero to the design values in 0--5000 turns (SR1/SR2 are the resonant sextupoles and SC1/SC2 the chromaticity sextupoles). Right: the excitation amplitude is zero before the excitation is turned on and stays at $150~\mu$rad from turn 5000 until the end of the extraction (the gray dashed line marks the excitation turn-on).}
\label{fig:timing}
\end{figure}

The longitudinal localized excitation slow extraction simulation is based on a timescale of about 1~s, and the timing of the extraction process is shown in Fig.~\ref{fig:timing}. (1) Sextupole-field ramp stage (0--5000 turns). In the first 5000 turns, the field strengths of the two resonant sextupoles and the two chromaticity sextupoles were linearly ramped from zero to their design values. During this process, the transverse stable triangle area gradually shrank to its design value of $64\,\pi$~mm$\cdot$mrad. (2) Extraction stage (5000--1000000 turns). Starting from turn 5000, the localized transverse excitation signal was turned on, applying an excitation amplitude of $150~\mu$rad once every 3 turns, and the excitation interval kept expanding under the rate feedback described in Section~\ref{sec:windowfb}, with its boundary $\phi_{\text{th}}(n)$ advancing continuously. Throughout the extraction, the RF cavity voltage was kept at $V_{\text{RF}}=150$~V, and the synchronous phase was maintained at $0^\circ$.

\begin{figure}[htbp]
\centering
\includegraphics[width=\columnwidth]{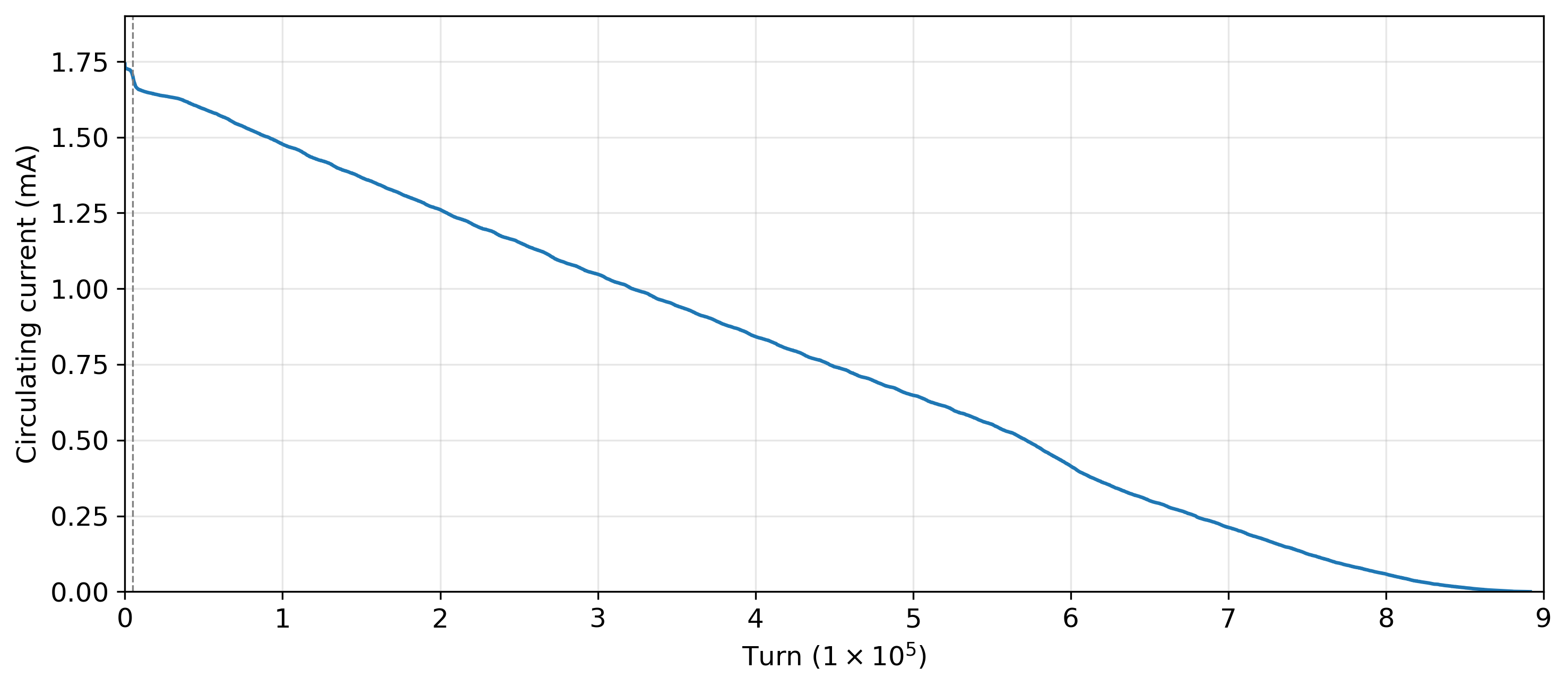}%
\caption{Evolution of the circulating beam current of the longitudinal localized excitation simulation versus turn number. The gray dashed line marks the excitation turn-on.}
\label{fig:intensity}
\end{figure}

\begin{figure}[htbp]
\centering
\includegraphics[width=\columnwidth]{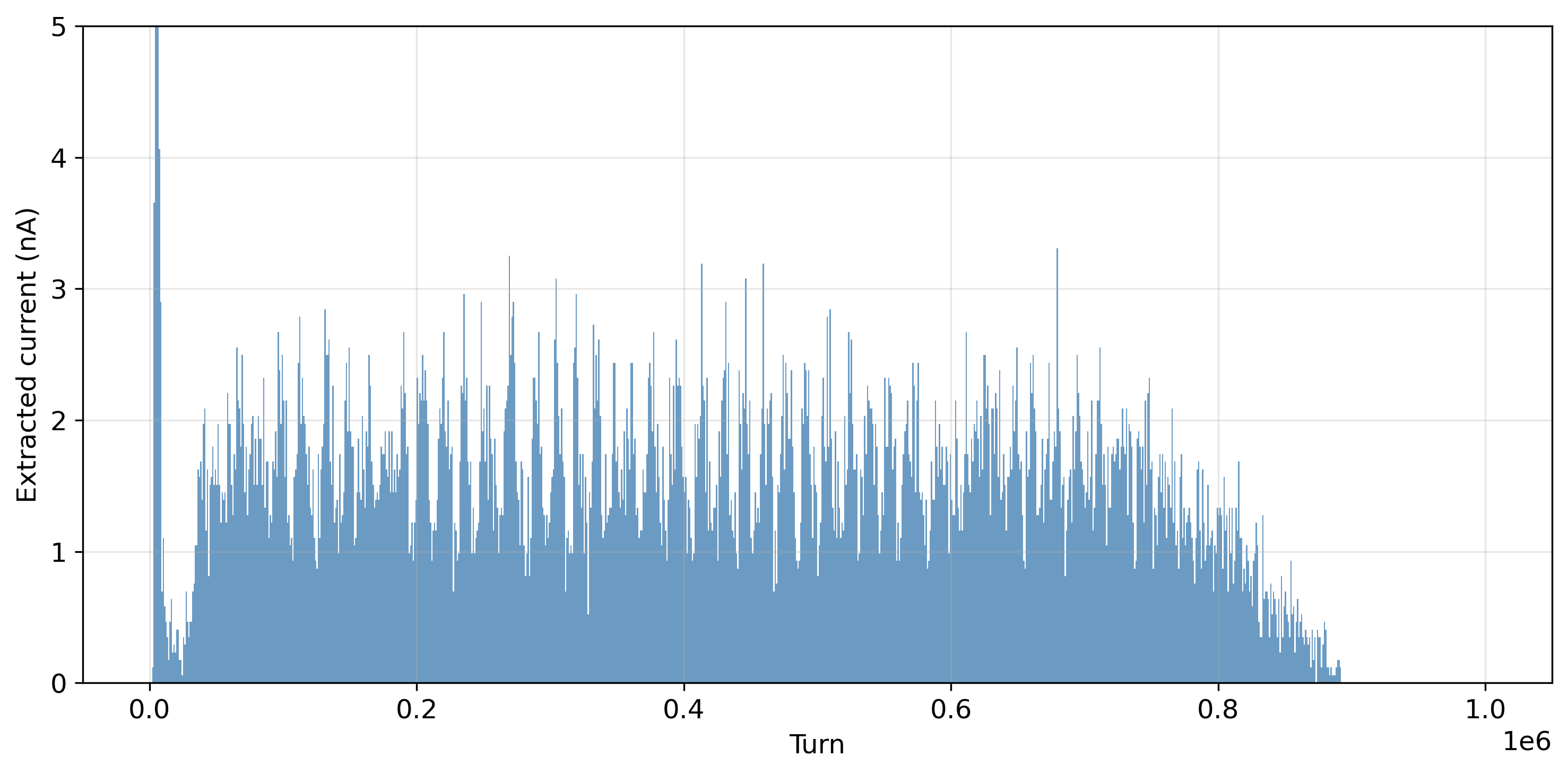}%
\caption{Time structure of the extracted beam (bin width = 1000 turns).}
\label{fig:spill}
\end{figure}

\paragraph*{(2) Simulation results of longitudinal localized excitation slow extraction.}
Figure~\ref{fig:intensity} shows the evolution of the circulating-beam current versus turn number during the extraction. During the sextupole ramp before the excitation was turned on, the lost particle fraction was 2.3\%. After the transverse excitation was turned on at turn 5000, the circulating current decreased smoothly under the interval expansion rate feedback, without current jumps or extraction interruptions, and the stored beam was smoothly depleted by the end of the simulation. Figure~\ref{fig:spill} shows the spill structure during the extraction, and the average extracted current over the extraction period was about 1.6~nA. The non-uniformity factor $R=\sigma/\mu$ is used to reflect the non-uniformity of the extracted beam in the time domain, where $\sigma$ and $\mu$ are the standard deviation and the mean of the extracted current. The non-uniformity factor of the extraction stage obtained in the simulation was 0.35.

\begin{figure}[htbp]
\centering
\includegraphics[width=\columnwidth]{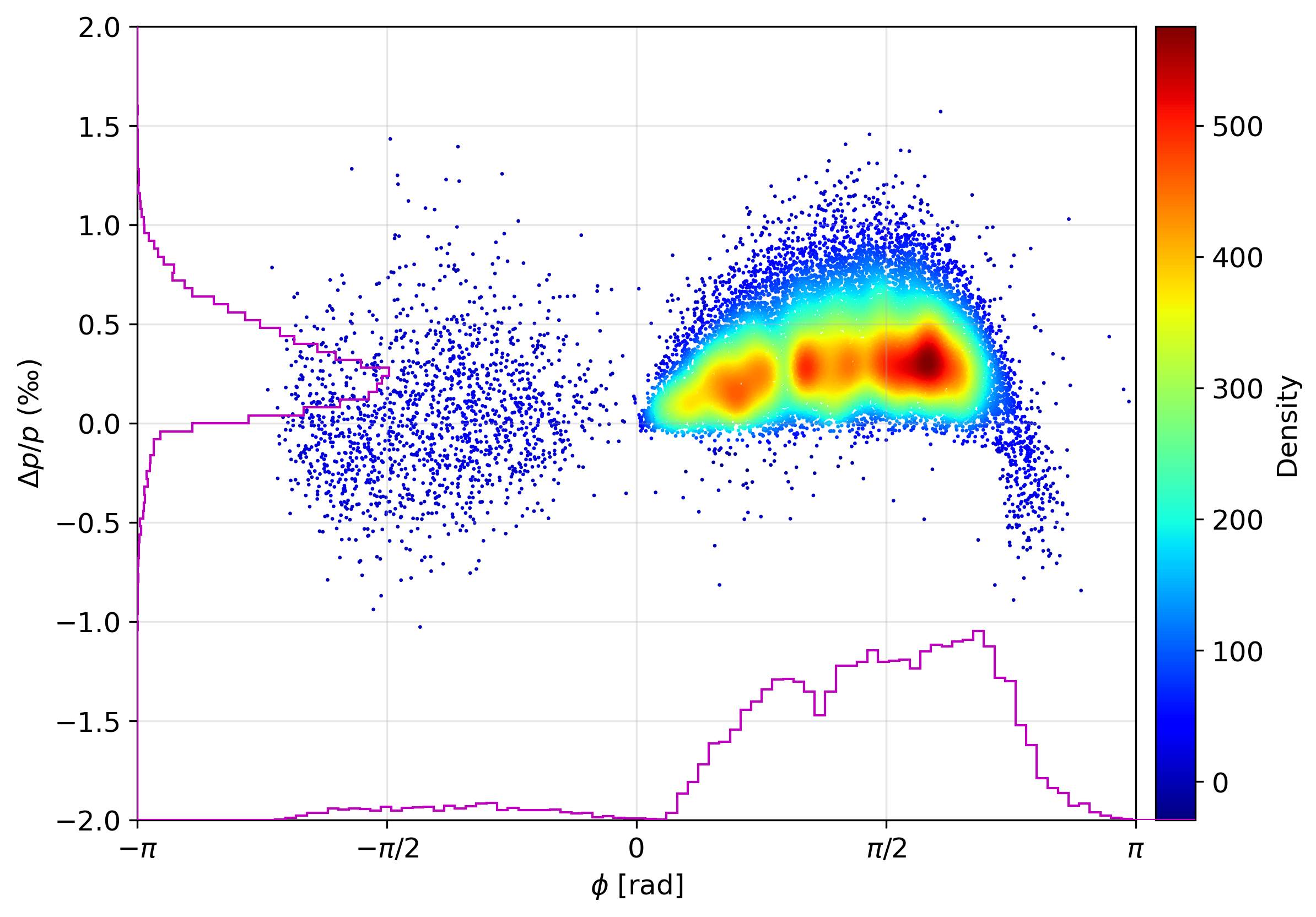}%
\caption{Longitudinal phase space ($\phi$--$\delta_p$) distribution of the extracted particles at the ES.}
\label{fig:phidp}
\end{figure}

The longitudinal phase space distribution of the extracted particles is shown in Fig.~\ref{fig:phidp}. Under the longitudinal localized excitation, the longitudinal phase space shape of the extracted particles was no longer the conventional bucket-shaped distribution: the energy spread was clearly compressed, and the $\delta_p$ projection presented a narrow peak, directly reflecting the ``selective extraction'' of low energy spread particles by the longitudinal localized excitation. The momentum spread standard deviation of the extracted beam was $0.246\times10^{-3}$, and the corresponding energy spread standard deviation was $\sigma_E=0.49\times10^{-3}$. This is about 21\% of the initial circulating beam energy spread of $2.30\times10^{-3}$. This result demonstrates that even when the circulating beam energy spread is large, the longitudinal localized excitation method still reduces the extracted beam energy spread significantly, because it excites only the low energy spread particles.

\paragraph*{(3) Energy spread comparison with the RF-KO slow extraction simulation.}
To quantitatively evaluate the energy spread reduction effect of the longitudinal localized excitation method, a comparative RF-KO third-order resonant slow extraction simulation was carried out under identical conditions. The RF-KO slow extraction simulation used exactly the same lattice, beam intensity, and space charge settings as the longitudinal localized excitation slow extraction simulation, except that the extraction cavity voltage was 40~V. Its initial distribution was obtained by lowering the cavity voltage of the captured and accelerated 10~MeV proton beam to 40~V. 
The comparison uses the following quantitative metrics. Let the energy spread of the evaluated particle set be $\{\delta_{E,i}\}$ ($i=1,\ldots,N$); the energy spread standard deviation is defined as

\begin{equation}
	\sigma_E=\sqrt{\frac{1}{N}\sum_{i=1}^{N}\left(\delta_{E,i}-\bar{\delta}_E\right)^2},\qquad \bar{\delta}_E=\frac{1}{N}\sum_{i=1}^{N}\delta_{E,i}
\end{equation}
where $\bar{\delta}_E$ is the mean energy spread. 

It should be noted that the energy spread of a beam extracted by single-sided excitation has a systematic mean offset; this offset corresponds to a correctable systematic offset of the extraction energy reference and is not part of the beam energy spread itself. This paper therefore takes the energy spread standard deviation $\sigma_E$ as the main metric of the extracted beam energy spread. To characterize the tail width of the energy spread distribution, the 95th-percentile half-width is defined as

\begin{equation}
	\delta_{E,95\%}=\frac{1}{2}\left(\left|\delta_E^{2.5\%}\right|+\left|\delta_E^{97.5\%}\right|\right)
\end{equation}
where $\delta_E^{2.5\%}$ and $\delta_E^{97.5\%}$ are the 2.5\% and 97.5\% quantiles of the $\delta_E$ distribution.

\begin{figure}[htbp]
\centering
\includegraphics[width=\columnwidth]{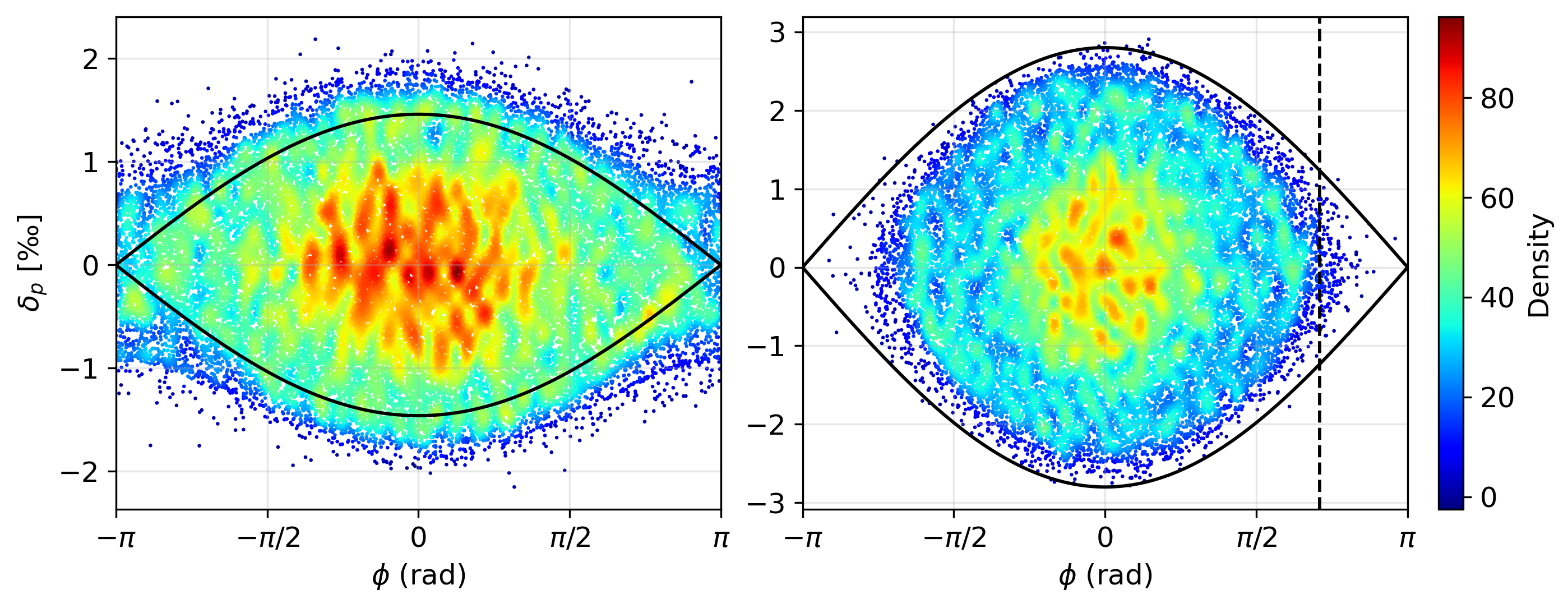}%
\caption{Initial longitudinal phase space distributions of the simulated beams. Left: RF-KO simulation (40~V): the bucket half-height($\delta_p$) is $1.46\times10^{-3}$; Right: longitudinal localized excitation simulation (150~V): the bucket half-height($\delta_p$) is $2.8\times10^{-3}$.}
\label{fig:initcmp}
\end{figure}

\begin{figure}[htbp]
\centering
\includegraphics[width=0.95\columnwidth]{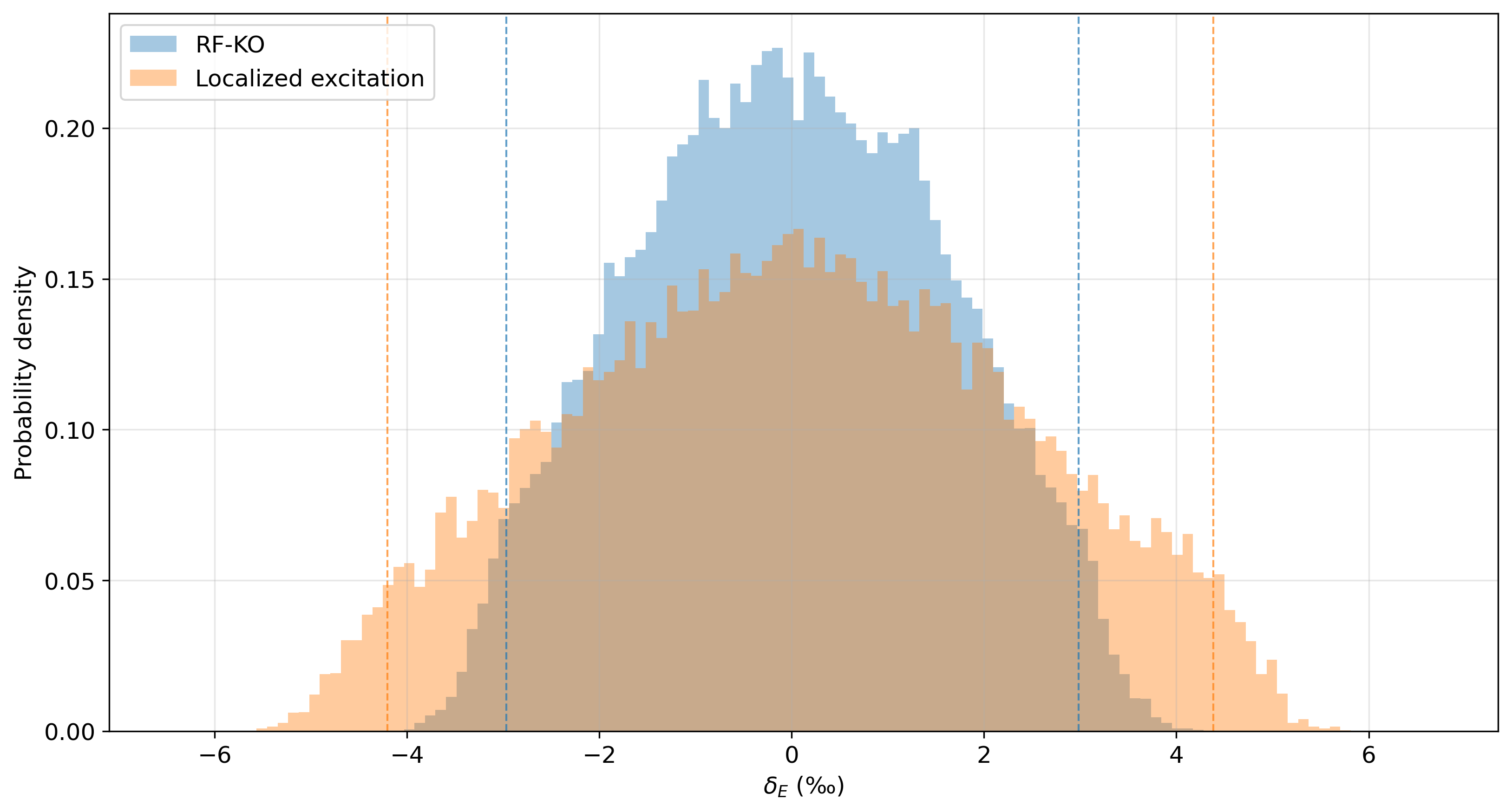}%
\caption{Comparison of the initial beam energy spread probability density distributions (dashed lines: 2.5\% and 97.5\% quantiles).}
\label{fig:initspread}
\end{figure}

The initial longitudinal phase space distributions and energy spread distributions of the two methods are compared in Figs.~\ref{fig:initcmp} and \ref{fig:initspread}. The initial beam momentum spread standard deviations are $0.805\times10^{-3}$ and $1.156\times10^{-3}$, corresponding to energy spread standard deviations of $1.60\times10^{-3}$ and $2.30\times10^{-3}$, respectively; the corresponding 2.5\%--97.5\% quantile ranges of the energy spread of the two initial distributions are $[-2.97,2.98]\times10^{-3}$ and $[-4.20,4.38]\times10^{-3}$, respectively.

\begin{table*}
	\caption{\label{tab:compare}Comparison of the extracted beam energy spread between the longitudinal localized excitation and RF-KO.}
	\begin{ruledtabular}
		\begin{tabular}{lcc}
			Parameter & RF-KO & Longitudinal localized excitation \\
			\hline
			Initial energy-spread std.\ dev. ($\sigma_E$) & $1.60\times10^{-3}$ & $2.30\times10^{-3}$ \\
			Extracted-beam energy-spread std.\ dev. ($\sigma_E$) & $1.43\times10^{-3}$ & $0.49\times10^{-3}$ \\
			Extracted-beam energy-spread 95$\%$ half-width ($\delta_{E,95\%}$) & $2.65\times10^{-3}$ & $1.00\times10^{-3}$ \\
		\end{tabular}
	\end{ruledtabular}
\end{table*}

\begin{figure}[htbp]
\centering
\includegraphics[width=\columnwidth]{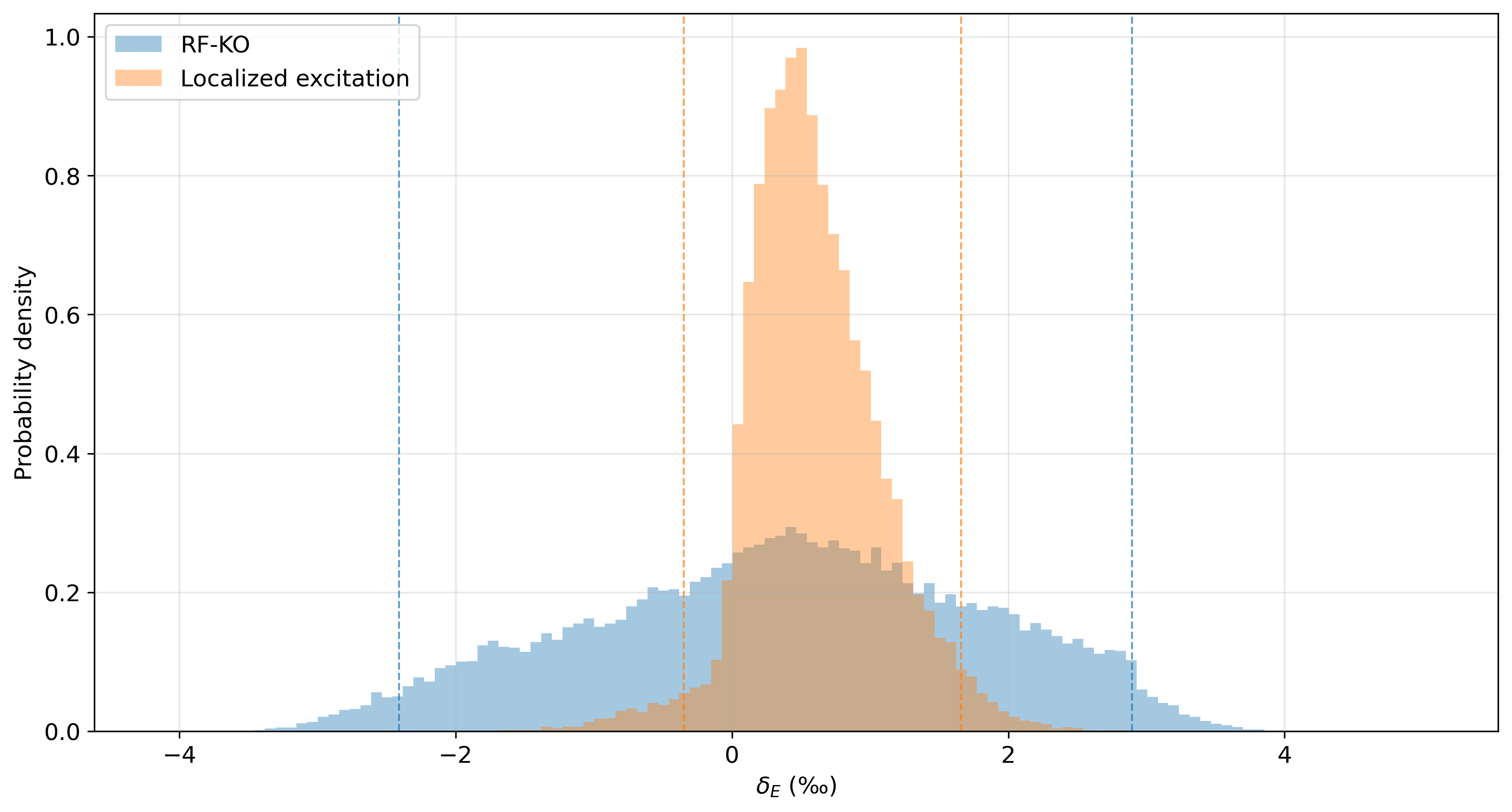}%
\caption{Comparison of the energy spread probability density distributions between the RF-KO and the longitudinal localized excitation extracted beams (dashed lines: 2.5\% and 97.5\% quantiles). The energy spread standard deviation is $0.49\times10^{-3}$, only about 34\% of the $1.43\times10^{-3}$ of the RF-KO.}
\label{fig:escompare}
\end{figure}

Figure~\ref{fig:escompare} compares the energy spread distributions of the RF-KO slow extracted beam and the longitudinal localized excitation slow extracted beam, and the quantitative results are summarized in Table~\ref{tab:compare}. The RF-KO extracted beam had an energy spread standard deviation of $1.43\times10^{-3}$ and an energy spread 95th-percentile half-width of $2.65\times10^{-3}$; the longitudinal localized excitation extracted beam had an energy spread standard deviation of $0.49\times10^{-3}$ and an energy spread 95th-percentile half-width of $1.00\times10^{-3}$. The corresponding 2.5\%--97.5\% quantile ranges are $[-2.41,2.89]\times10^{-3}$ and $[-0.35,1.66]\times10^{-3}$, respectively. The energy spread standard deviation of the longitudinal localized excitation extracted beam was thus only about 21\% of the initial circulating beam value of $2.30\times10^{-3}$, and only about 34\% of the $1.43\times10^{-3}$ of the RF-KO extracted beam, even though the cavity voltage of the latter had already been lowered to 40~V.

\section{\label{sec:disc}Discussion}

The simulations in this paper are based on a timescale of about 1 s, and the above analysis likewise refers to 1 s slow extraction. The phenomena discussed in this section, namely extraction outside the excitation interval and the non-ideal extraction arm, are determined by the intrinsic ring parameters and the excitation scheme. They exist on the 1–10 s slow extraction timescale and are not limited to the simulated duration of about 1 s; the discussion is therefore equally applicable to 1–10 s slow extraction.

\subsection{\label{sec:mech}Mechanism of Reducing the Extracted Beam Energy Spread by the Longitudinal Localized Excitation}

\begin{figure}[htbp]
\centering
\includegraphics[width=\columnwidth]{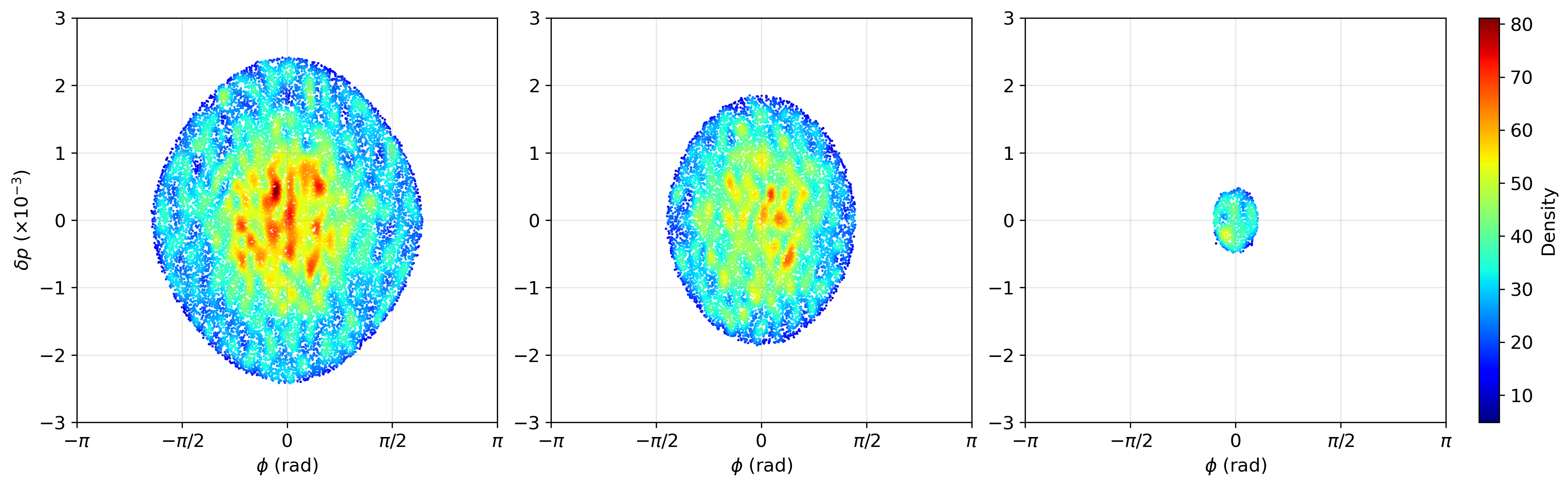}%
\caption{Longitudinal phase space of the surviving particles during the longitudinal localized slow extraction (left, middle, right: turns 100000, 400000, and 800000).}
\label{fig:layer}
\end{figure}

In the longitudinal phase space, the bucket boundary satisfies $\delta_p(\phi)=\delta_{\text{max}}\cos(\phi/2)$, where $\delta_{\text{max}}=2.8\times10^{-3}$ is the bucket half-height for an RF cavity voltage of 150~V. The particles in the excitation interval $[\phi_{\text{th}},\pi]$ have a momentum spread no larger than the bucket-boundary value at that phase, $\delta_{\text{sep}}(\phi_{\text{th}})=\delta_{\text{max}}\cos(\phi_{\text{th}}/2)$. As the threshold advances, this upper limit increases monotonically and approaches the bucket half-height in the final extraction stage. However, due to the longitudinal motion of the particles, each time the excitation interval boundary sweeps past a longitudinal-amplitude layer, the particles in that layer are completely extracted within the interval, so the momentum spread of the actually extracted particles is far smaller than the bucket envelope. The extraction process of the longitudinal localized excitation method can thus be viewed as the longitudinal bucket being extracted layer by layer from the outside in, with the particles of each layer excited only at the low energy spread phase segment inside the interval; the extracted particle energy spread is therefore low. Figure~\ref{fig:layer} shows the longitudinal phase space images of the surviving particles at turns 100000, 400000, and 800000 during the localized excitation slow extraction, directly displaying the ``layer-by-layer extraction'' phenomenon: the longitudinal phase space of the surviving particles is gradually ``scraped'' away from the full bucket shape, and the extraction always advances layer by layer from the excitation interval side inward.

The above layer-by-layer scan extraction mechanism is the physical origin of the fact that the energy spread of the longitudinal localized excitation extracted beam is significantly lower than that of the RF-KO extracted beam.

\subsection{\label{sec:outwin}Analysis of the Extraction outside the Excitation Interval}

\begin{figure}[htbp]
\centering
\includegraphics[width=0.9\columnwidth]{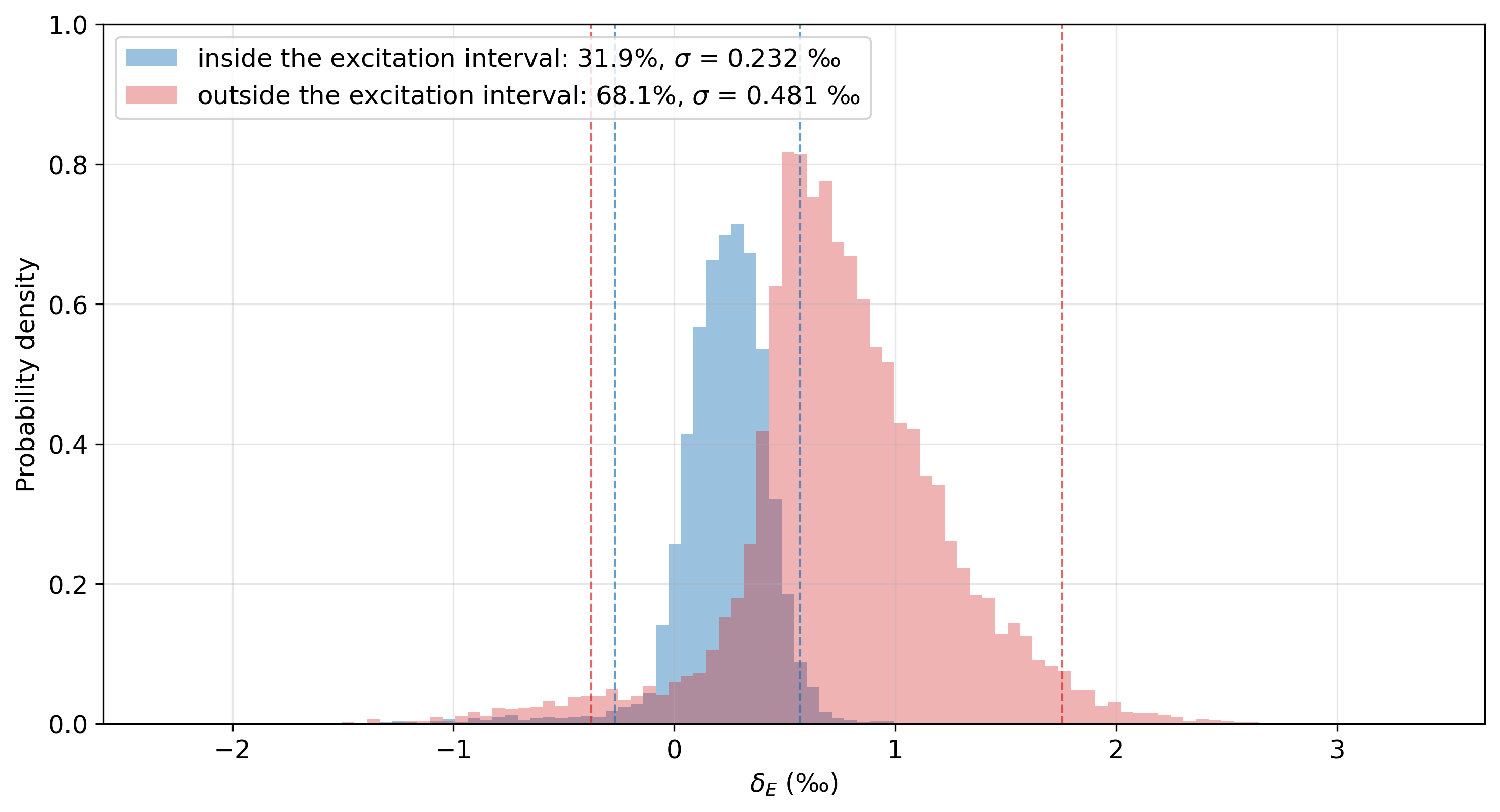}%
\caption{Energy-spread distributions of the extracted particles, divided by whether the particle phase at the extraction moment lies inside the then-current excitation interval: in-interval (blue, 31.9\%, $\sigma_E=0.23\times10^{-3}$) and out-of-interval (red, 68.1\%, $\sigma_E=0.48\times10^{-3}$) groups.}
\label{fig:inout}
\end{figure}

\paragraph*{(1) Phenomenon.} The longitudinal phase of every extracted particle at its extraction moment is compared with the excitation interval boundary $\phi_{\text{th}}(t)$ at that moment; based on this comparison, the extracted particles can be divided into an ``in-interval'' group and an ``out-of-interval'' group. The statistics are shown in Fig.~\ref{fig:inout}: in the longitudinal localized excitation slow extraction simulation of this paper, 31.9\% of the particles were extracted inside the excitation interval and 68.1\% outside; the energy spread standard deviation of the out-of-interval particles was $0.48\times10^{-3}$, about twice that of the in-interval particles ($0.23\times10^{-3}$). The out-of-interval extraction is the main factor limiting the further reduction of the extracted-beam energy spread, and it exists on the 1--10~s slow-extraction timescale.

\paragraph*{(2) Origins.} The extraction outside the excitation interval has two main origins. The first is the chromaticity effect. In below-resonance-line extraction, for particles with a positive momentum deviation, the combined action of the positive chromaticity and the positive momentum deviation makes the actual tune of the particle larger than the design value and closer to the third-order resonance line, thereby reducing the transverse stable-triangle area. If a particle is outside the excitation interval and its emittance exceeds the stable-triangle area under the chromaticity effect, it will be extracted outside the excitation interval. The second is the competition between the extraction response time and the synchrotron oscillation. After a particle enters the excitation interval, it needs several excitations for its transverse amplitude to grow beyond the stable triangle; meanwhile, the particle still needs some time to travel along the extraction arm to the electrostatic septum, during which it moves along a longitudinal constant-Hamiltonian curve, so that when it reaches the septum position and is extracted, its longitudinal phase may already be outside the excitation interval.

\paragraph*{(3) Suppression methods.} Since the chromaticity effect and the extraction response time are determined by the intrinsic parameters of the ring and by the layout of the extraction system, the out-of-interval extraction cannot be completely avoided, but it can be suppressed to a certain extent by appropriately increasing the excitation amplitude. A larger excitation amplitude shortens the extraction response time for the emittance to grow beyond the stable area, so the particle is more likely to complete its extraction inside the interval before sliding out of the excitation interval along the constant-Hamiltonian curve; it also avoids the case where an insufficient amplitude makes a particle pass through the interval back and forth many times and be extracted only after the interval has expanded. However, a larger excitation amplitude is constrained by the excitation power-supply hardware and aggravates the non-ideal extraction arm phenomenon (Section~\ref{sec:arm}), so a compromise is required.

\subsection{\label{sec:arm}Analysis of the Non-ideal Extraction Arm}

\begin{figure}[htbp]
\centering
\includegraphics[width=0.95\columnwidth]{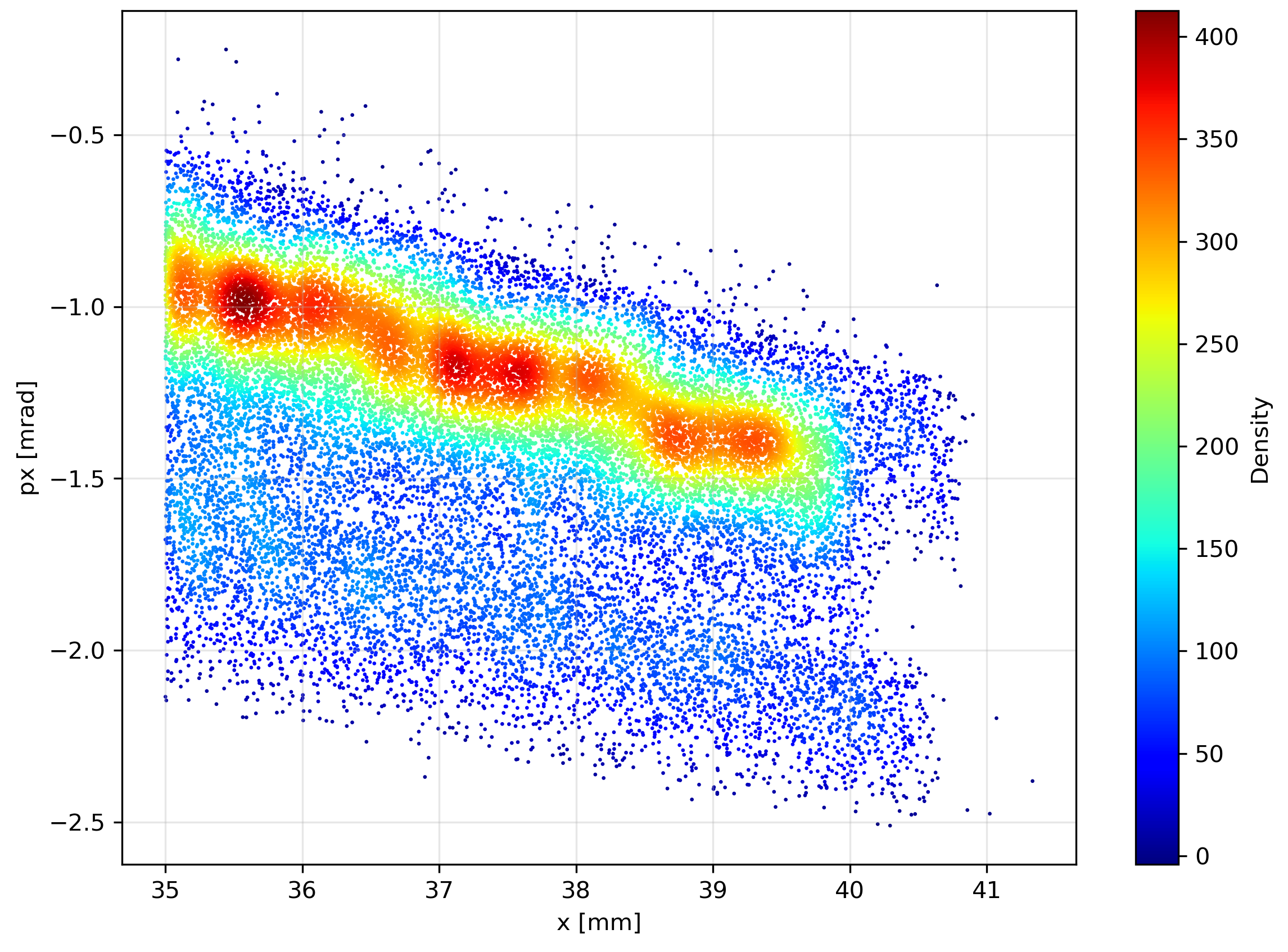}%
\caption{Transverse phase space distribution of the particles extracted by the longitudinal localized excitation. The particles form two extraction arms: the ideal arm ($p_x$ centered around $-1.2$~mrad) along the separatrix direction, and the nonideal arm ($p_x$ centered around $-1.9$~mrad) deviating from the separatrix direction.}
\label{fig:xpx}
\end{figure}

\begin{figure}[htbp]
\centering
\includegraphics[width=0.9\columnwidth]{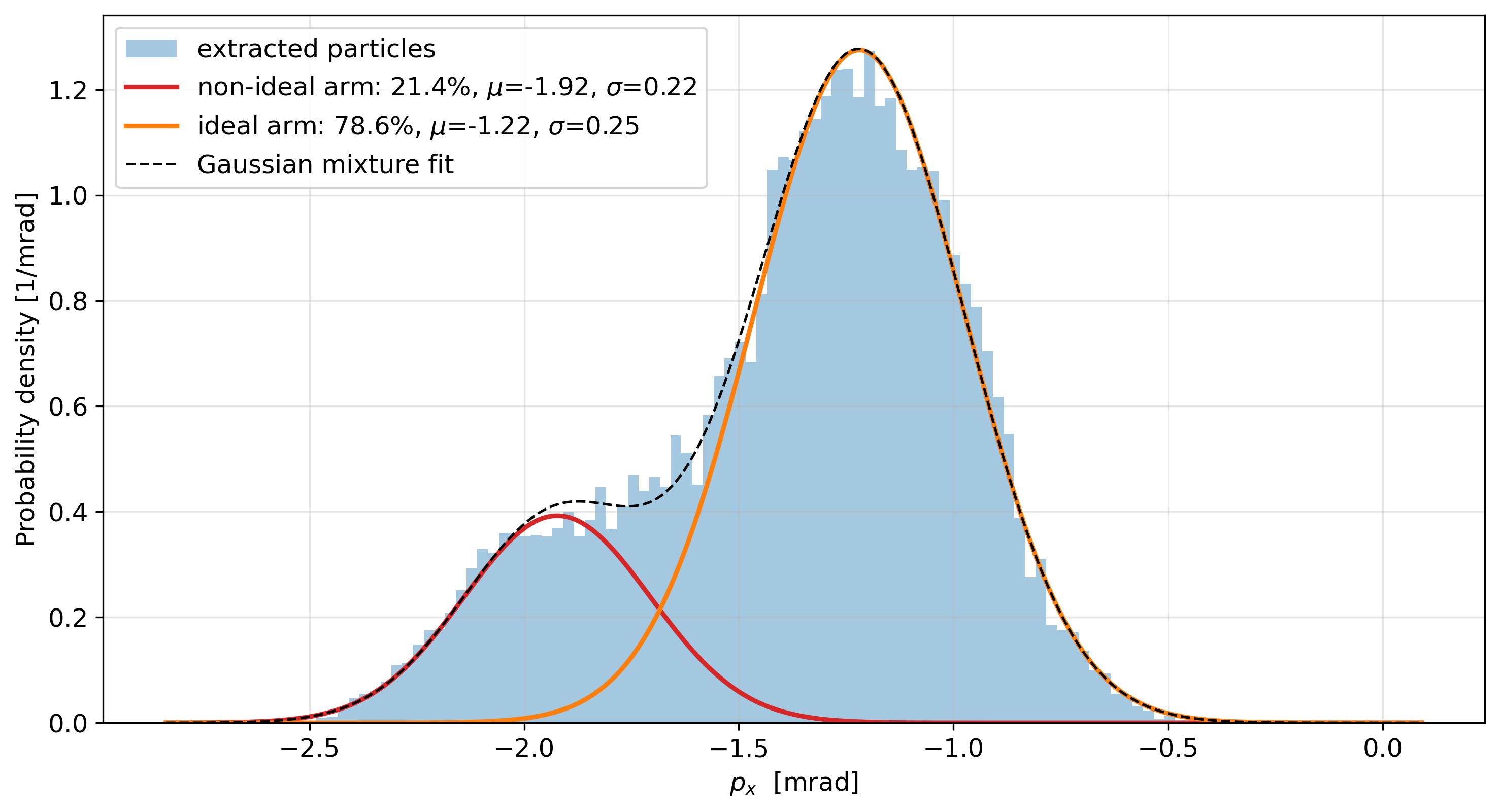}%
\caption{Probability-density histogram of $p_x$ of the extracted particles and the two-component Gaussian mixture fit. The ideal-arm component accounts for 78.6\% ($\mu=-1.22$~mrad, $\sigma=0.25$~mrad), and the nonideal-arm component for 21.4\% ($\mu=-1.92$~mrad, $\sigma=0.22$~mrad).}
\label{fig:pxfit}
\end{figure}

\paragraph*{(1) Phenomenon.} In the transverse phase space $(x,p_x)$, the extracted particles are not distributed strictly along a single extraction arm but form two ``extraction arms'', as shown in Fig.~\ref{fig:xpx}. On the ideal extraction arm, the particles grow their emittance adiabatically along the separatrix of the stable triangle and flow smoothly to the ES, with their direction at the ES exit consistent with the separatrix; on the non-ideal extraction arm, the extraction direction deviates from the separatrix arm, slightly increasing the transverse emittance of the extracted beam. The $p_x$ probability-density distribution of the extracted particles at the ES exhibited a clearly asymmetric bimodal structure; the distribution was fitted with a two-component Gaussian mixture model to describe the contributions of the two extraction arms, and the mixture weights were used to represent the particle fraction on each arm, as shown in Fig.~\ref{fig:pxfit}. The two fitted Gaussian components are as follows: the fraction of particles extracted along the ideal extraction arm was 78.6\%, with $\mu=-1.22$~mrad and $\sigma=0.25$~mrad; the fraction extracted along the nonideal extraction arm was 21.4\%, with $\mu=-1.92$~mrad and $\sigma=0.22$~mrad.

\begin{figure}[htbp]
\centering
\includegraphics[width=\columnwidth]{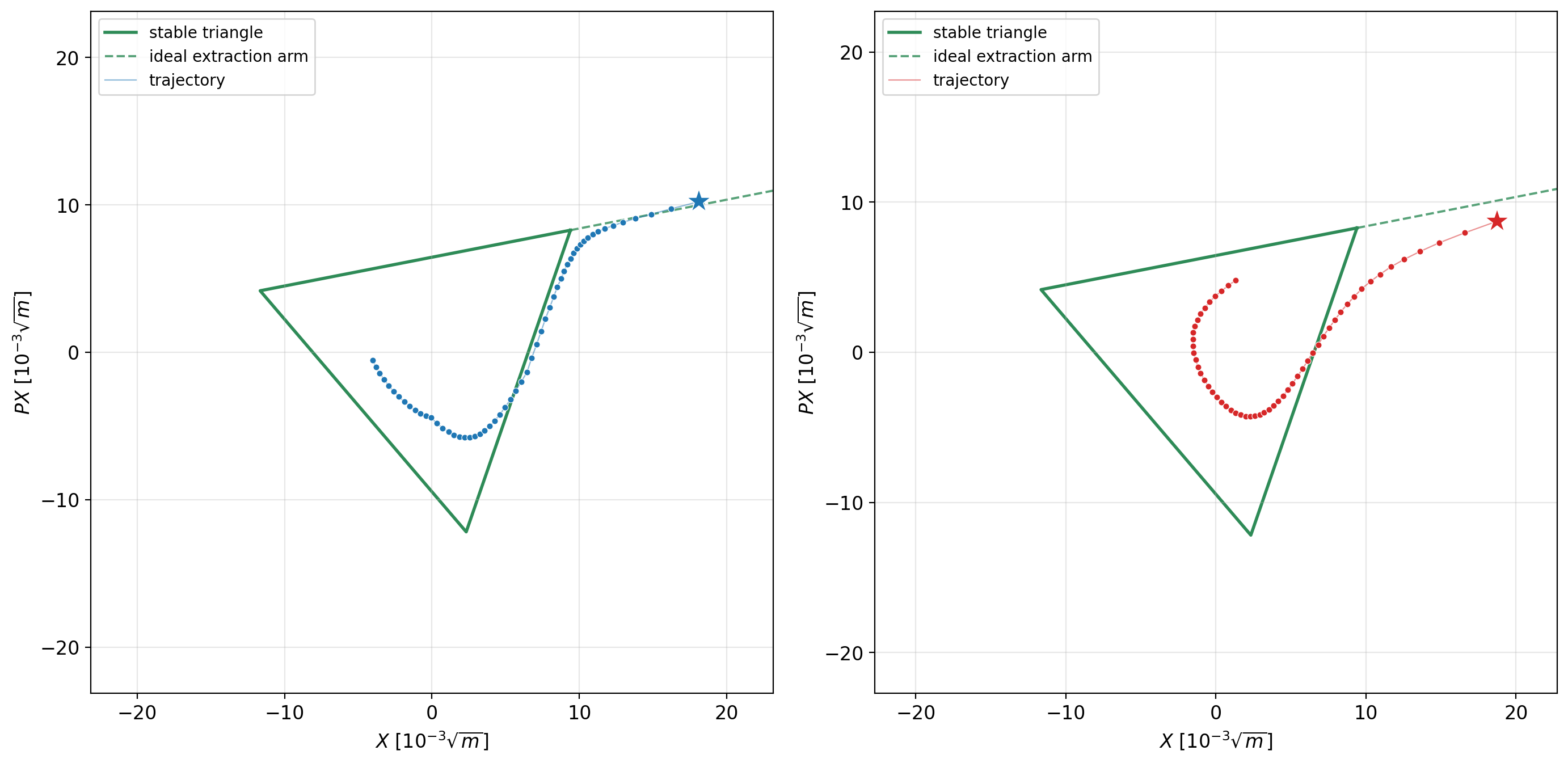}%
\caption{Two typical extraction trajectories at the ES under the longitudinal localized excitation. The green triangles are the stable triangles, and the asterisks mark the extraction moments. Left: ideal extraction arm; right: non-ideal extraction arm.}
\label{fig:paths}
\end{figure}

\paragraph*{(2) Origins.} The root cause of the non-ideal extraction arm is that the excitation amplitude is too large compared with the single-step amplitude growth at the stable-triangle boundary. According to the way a particle crosses the stable triangle, the extracted particles can be divided into two classes; Fig.~\ref{fig:paths} shows two typical extraction paths at the ES, plotted from the above simulations. The first class (ideal): Inside the excitation interval, the particle is excited and its emittance grows continuously; when its amplitude has grown to the stable-triangle area, it has just left the excitation interval, and it then flows to the ES along the separatrix of the stable triangle, with the extraction direction consistent with the separatrix arm, forming the ideal extraction arm. The second class (non-ideal): After the particle emittance has grown to the stable triangle size, the particle is still inside the excitation interval, and the kicks push it gradually away from the ideal extraction arm until it is extracted, so its extraction position may not lie on the ideal extraction arm.

Meanwhile, a longer total extraction time and a slower variation of the excitation interval reduce the phase span of the excitation interval experienced by a particle before extraction. After crossing the triangle, the particles quickly leave the interval and are no longer kicked, so they are more likely to flow out adiabatically along the separatrix arm, and fewer particles are pushed directly over the triangle. When the total extraction time is shorter, the excitation interval expands faster; particles that have crossed the stable triangle remain inside the excitation interval and continue to be kicked during their outflow to the ES, so more particles are pushed directly over the triangle.

The extraction positions and angles of the non-ideal arm particles deviate from the design trajectory of the extraction channel, increasing the extracted beam emittance and potentially causing additional beam loss downstream of the ES. This warrants attention in applications with stringent requirements on the transverse quality of the extracted beam.

\paragraph*{(3) Suppression measures.} Based on the above origins, the non-ideal extraction arm can be suppressed in the following ways. (1) Reducing the expansion rate of the excitation interval. A slower expansion reduces the number of times a particle is excited inside the excitation interval, making it less likely to be pushed directly onto the non-ideal extraction arm. In verification simulations, when the total extraction time was increased from about 0.1~s to 1~s, the non-ideal arm fraction dropped from 57.4\% to 21.4\%; when the total extraction time was further increased to 10~s, the non-ideal arm fraction was comparable to that of the 1~s extraction. However, a slower interval scan simultaneously increases the out-of-interval extraction fraction, so the scan rate must be chosen by weighing the two non-ideal phenomena. (2) Compromise selection of the excitation amplitude. Reducing the excitation amplitude brings the two extraction arms significantly closer together, but a slower extraction response increases the out-of-interval extraction fraction and slightly enlarges the energy spread; the excitation amplitude must therefore be a compromise between the out-of-interval extraction and the nonideal arm.

\subsection{\label{sec:limit}Limitations and Outlook}

The longitudinal localized excitation method has an intrinsic contradiction in the choice of the excitation amplitude: increasing the excitation amplitude shortens the extraction-response time, so that more particles are extracted inside the excitation interval and the extracted beam energy spread is reduced. However, the non-ideal extraction arm originates from the excitation amplitude being too large and requires a reduced excitation amplitude to be suppressed. The requirements of the in-interval extraction fraction and of the non-ideal arm fraction on the excitation amplitude thus constrain each other; these two phenomena inevitably coexist in the longitudinal localized excitation method, and the excitation amplitude can only be chosen as a compromise between them. Whatever the compromise, the excitation amplitude required by the longitudinal localized excitation method is about two orders of magnitude higher than that of the conventional RF-KO method, significantly raising the requirement on the excitation power supply. Meanwhile, the method requires the power supply to generate a duty-cycle-tunable square wave, which is more difficult to realize than the continuous sinusoidal amplitude modulation of conventional RF-KO. Prior to carrying out longitudinal localized excitation experiments, the existing RF-KO excitation system needs to be evaluated and upgraded.

In addition, all extraction simulations in this paper use a single-harmonic RF system, and the particle longitudinal distribution has a standard bucket shape, which is one of the factors determining the lower limit of the particle energy spread in the excitation interval. In the future, the longitudinal phase space can be manipulated with multiple harmonics, for example by superposing higher harmonics to reshape the bucket and construct flatter constant-Hamiltonian curves in the edge phase region, thereby further compressing the particle energy spread in the excitation interval. Combined with the longitudinal localized excitation method, this could further reduce the extracted beam energy spread.

\section{\label{sec:conclusion}Conclusions}

This paper addresses the problem of large extracted beam energy spread in low-energy slow extraction in synchrotrons by proposing the longitudinal localized excitation slow extraction method. Using the parameters of the XiPAF-Upgrading Synchrotron and the Xsuite particle-tracking program, it then presents a simulation study of the reduction of extracted beam energy spread by longitudinal localized excitation. The simulation adopted the dynamically moving excitation interval with the interval expansion rate feedback strategy and completed the extraction of the whole bunch under an extraction cavity voltage of 150~V and an extraction time of about 1~s. The phenomena analyzed in this paper---extraction outside the excitation interval and the non-ideal extraction arm---are determined by the intrinsic parameters of the ring and by the excitation scheme and exist on the 1--10~s slow-extraction timescale, so the conclusions of this paper are equally applicable to slow extraction on that timescale. The main conclusions are as follows. (1) The longitudinal localized excitation method can effectively reduce the extracted beam energy spread without lowering the RF cavity voltage, or with only a slight lowering of it. The standard deviation of the extracted-beam energy spread was reduced to $0.49\times10^{-3}$, only 21\% of that of the initial circulating beam ($2.30\times10^{-3}$) and 34\% of that of the RF-KO extracted beam($1.43\times10^{-3}$). (2) The two non-ideal phenomena limiting the further reduction of the extracted beam energy spread were analyzed. The first is the extraction outside the excitation interval: 68.1\% of the particles were extracted outside the excitation interval, and their energy spread standard deviation was about twice that of the in-interval particles, making it the main limiting factor of the extracted beam energy spread; it can be suppressed by appropriately increasing the excitation amplitude. The second is the non-ideal extraction arm: about 21.4\% of the particles were extracted at angles deviating from the ideal separatrix arm. The suppression of both phenomena requires a compromise selection of the excitation amplitude.

In summary, the longitudinal localized excitation slow extraction method provides an effective solution to the challenging problem of large energy spread in low-energy slow extraction in synchrotrons, and is of great significance for improving extracted-beam quality and broadening the applications of slow extraction. In particular, this method is highly suitable for low-energy or high-intensity slow-extraction scenarios. Future work will upgrade the excitation power supply, conduct parameter studies that combine scan-parameter optimization with excitation amplitude optimization, and experimentally verify the reduction of extracted-beam energy spread by longitudinal localized excitation on the XiPAF-Upgrading accelerator.

\begin{acknowledgments}
This work was supported by the Open Research Project of the National Key Laboratory of Intense Pulsed Radiation Simulation and Effect (No. NKLIPR2505).

\end{acknowledgments}

\bibliography{Ref}

\end{document}